\documentclass[acmsmall,screen,nonacm]{acmart}
\setcopyright{none}
\renewcommand\footnotetextcopyrightpermission[1]{}
\acmYear{2027}
\acmDOI{}
\usepackage{subcaption}
\usepackage{mathtools}
\usepackage{array}
\usepackage{multirow}
\usepackage{xspace}
\usepackage{listings}
\usepackage{pgfplots}
\pgfplotsset{compat=1.18}
\usepgfplotslibrary{groupplots}
\usepackage[capitalize,noabbrev]{cleveref}
\definecolor{linkblue}{HTML}{0071BC}
\hypersetup{citecolor=linkblue, linkcolor=linkblue, urlcolor=linkblue}
\definecolor{plotviolet}{HTML}{483E8C}
\definecolor{plotblue}{HTML}{1B76D2}
\definecolor{plotorange}{HTML}{DC8969}
\pgfplotsset{
  paperplot/.style={/pgf/number format/assume math mode=true,
    label style={font=\sffamily\footnotesize}, tick label style={font=\sffamily\footnotesize, /pgf/number format/assume math mode=true},
    legend style={font=\sffamily\footnotesize, draw=none, fill=white, fill opacity=0.8, text opacity=1},
    legend cell align=left, every node near coord/.append style={font=\sffamily\footnotesize, text=black},
    axis line style={black, thin}, tick style={black, thin}, tick align=outside, tick pos=left,
    grid style={dashed, black!15, very thin}, ymajorgrids, scaled ticks=false},
  plotA/.style={plotorange, thick}, plotB/.style={plotviolet, thick}}

\newcommand{\tool}{\textsc{Farm}\xspace}

\newcommand{\rqref}[1]{\textbf{RQ#1}}
\usepackage{soul}
\sethlcolor{yellow}
\soulregister{\cite}{7}\soulregister{\citep}{7}\soulregister{\citet}{7}
\soulregister{\ref}{7}\soulregister{\cref}{7}\soulregister{\Cref}{7}
\soulregister{\emph}{1}\soulregister{\texttt}{1}\soulregister{\textbf}{1}
\newcommand{\uthought}[1]{#1}

\newcommand{\finding}[2]{\par\smallskip\noindent\fcolorbox{black!35}{black!3}{\parbox{\dimexpr\linewidth-2\fboxsep-2\fboxrule}{\small\textbf{#1.} #2}}\par\smallskip}
\newif\ifwithappendix\withappendixtrue

\newcommand{\papertitle}{FARM: Cost-Effective Compiler Bug Detection via Agentic Reasoning and CPU Co-Allocation}

\begin{document}

\title{\texorpdfstring{\uthought{\papertitle}}{\papertitle}}

\author{Zhiyang Chen}
\affiliation{%
  \institution{ETH Zurich}
  \country{Switzerland}
}
\affiliation{%
  \institution{University of Toronto}
  \country{Canada}
}

\author{Fan Long}
\affiliation{%
  \institution{University of Toronto}
  \country{Canada}
}

\author{Zhendong Su}
\affiliation{%
  \institution{ETH Zurich}
  \country{Switzerland}
}
\authorsaddresses{}

\begin{abstract}
LLM coding agents can assist in compiler wrong-code testing, where a deterministic C program without undefined behavior prints different outputs at -O0 and -O3.
Yet naive CPU offloading exposes a sharp throughput paradox: it cuts token cost substantially and raises candidate volume 3.6x, yet finds fewer distinct valid bugs than standalone Claude Code because validity collapses from 68\% to 22\%.
We show that this paradox arises because expensive LLMs author new generators dynamically while CPU execution remains an essential check whose feedback is sparse, delayed, and noisy with undefined behavior.
We formulate this two-level orchestration problem and present FARM, a decoupled compiler-testing framework combining soft-doubling Thompson Sampling, strict validity-gated scheduling, event-triggered builder callbacks, and four-level lazy online deduplication.
Across 53 paired dual-rater GCC runs, decoupled short-context execution consistently cuts per-run LLM cost by 42\%--49\% compared to standalone Claude Code, and under hybrid L3 deduplication (combining exact first-failing commits with release-and-pass grouping) 6-core FARM finds 2.3x more distinct valid bug groups across eight paired blocks (p = 0.047).
In our hard-pinned physical-core and builder-count studies, strict valid-only FARM outperforms both our initial decoupled baseline and standalone Claude Code across every aggregate metric, reaching \$3.24 per valid bug group at 6 cores (vs.\ \$18.00 for standalone) and down to \$2.35 as the core-to-builder ratio increases.
Across our project, our agents uncovered bugs leading to 218 human-reviewed bug reports (156 confirmed, 68 fixed), including 107 GCC wrong-code reports (87 confirmed, 36 fixed), 71 LLVM reports (44 confirmed, 15 fixed), and 40 reports across Solidity compilers, SMT solvers, and the formally verified C compiler CompCert (2 fixed).
\end{abstract}


\maketitle

\section{Introduction}\label{sec:intro}

\uthought{Large language model (LLM) agents are very good at tasks whose results are easy to verify. Even when generating a solution is hard, an agent can still produce good results as long as a reliable check tells it whether each attempt is right.}
When the check is cheap and exact, a failed attempt costs little, and a success needs no human to confirm it.
Program search with LLMs has found new mathematical constructions in this way~\citep{romera2024funsearch,novikov2025alphaevolve}.

\uthought{Compiler testing is a perfect target for this kind of work.}
To show a miscompilation, it is enough to find one C program for which two builds of the same compiler, for example at \texttt{-O0} and \texttt{-O3}, print two different results.
\uthought{In the past, the community has built many techniques that try to find such programs}, from random generators like Csmith~\citep{yang2011csmith} and YARPGen~\citep{livinskii2020yarpgen} to mutation-based and LLM-based approaches (\cref{tab:prior}).
Yet new silent wrong-code bugs in a mature compiler remain rare: since 2022, public bug lists of prior works contain 261 GCC reports, only 58 of which carry the \texttt{wrong-code} keyword~\citep{livinskii2023loops,ni2025legofuzz}.
Using sanitizer-guarded differential testing, our agents have already uncovered bugs that we reviewed and submitted as 107 GCC miscompilation reports (87 confirmed, 36 fixed) and 111 reports across LLVM, CompCert, Solidity compilers, and Satisfiability Modulo Theories (SMT) solvers (\cref{sec:bg-prior,sec:extension}).
\uthought{The scope of this work is therefore specifically wrong-code bugs}, which silently corrupt compiled binaries without crashing.
Yet while coding agents can already uncover real miscompilations, running them naively at scale is expensive and wasteful, raising a fundamental systems question: how should we jointly allocate costly LLM agents and CPU cores for open-ended bug discovery?

\begin{figure}[t]
  \centering
  \includegraphics[width=0.88\linewidth]{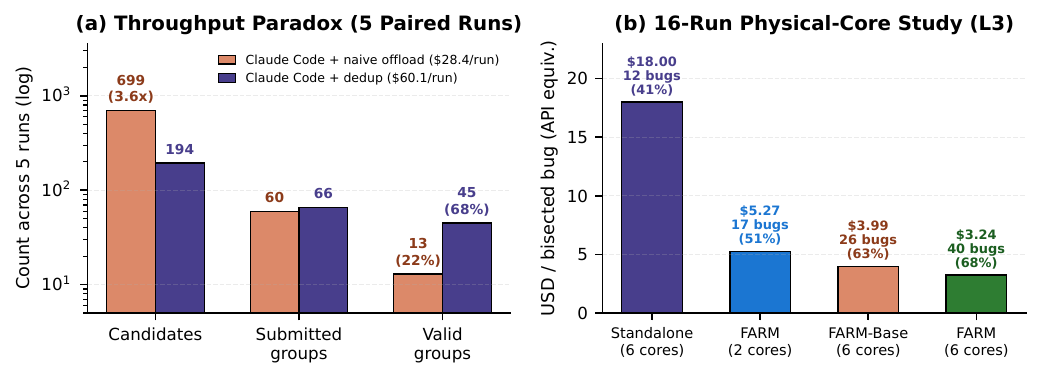}
  \caption{\uthought{(a)~The throughput paradox across five paired two-hour GCC runs: adding naive CPU offloading to Claude Code produces $3.6\times$ more candidates (699 vs.\ 194) at lower token cost, yet yields fewer dual-rater-valid bug groups (13 vs.\ 45) as validity collapses from 68\% to 22\%. (b)~In our 4-block (16-run) strict valid-only, hard-pinned physical-core study (91.5\% dual-rater agreement, hybrid L3 deduplication; \cref{tab:route2-main}), 6-core \tool reaches \$3.24 per valid group ($5.6\times$ below \texttt{Standalone}; $4.34\times$--$8.22\times$ under leave-one-block-out), whereas starving a team at 2 physical cores inflates cost to \$5.27/group.}}
  \label{fig:paradox-funnel}
\end{figure}

\paragraph{The problem.}
\uthought{In our motivating study of off-the-shelf coding agents on GCC (\cref{sec:motivation}), we observed that standalone agents waste substantial compute on saturated random fuzzers, slow manual bisection, and waiting on local test execution loops.
An intuitive fix is to offload test execution to an asynchronous CPU pool (\cref{app:legacy-farm}).
Yet when we compared Claude Code\footnote{Throughout this paper, ``Claude Code'' refers to Claude Code \texttt{v2.1.323} (December~2026) running Claude Opus~5.5 at medium effort.} with naive CPU offloading (\texttt{FARM-Base}) against standalone Claude Code equipped with the same domain knowledge and online deduplication (\texttt{Standalone}), a sharp \emph{throughput paradox} emerged (\cref{fig:paradox-funnel}a): naive offloading produced $3.6\times$ more candidate programs (699 vs.\ 194) at substantially lower token cost (\$28.4 vs.\ \$60.1 per run), but found \emph{fewer} distinct valid bugs (13 vs.\ 45 across five paired runs) because validity collapsed from 68\% to 22\%.}

\paragraph{Where existing systems fall short.}
\uthought{Why did standard CPU offloading make bug yield worse? Because LLM-based compiler testing violates the core assumptions of both classic fuzzing and existing agent-optimization systems (\cref{sec:formulation}).
Classic fuzzing schedulers~\citep{boehme2016aflfast,boehme2018stads} assume test generators are fixed and free, CPU throughput is the sole bottleneck, and feedback (coverage or crashes) is dense and unambiguous; here, expensive LLMs author generators dynamically over an extreme heavy-tailed pool (91\% yield zero valid bugs while the top 5\% yield 72\%).
Conversely, existing agent optimizers, from LLM serving schedulers~\citep{lin2024parrot} to evolutionary LLM--CPU search such as FunSearch~\citep{romera2024funsearch} and AlphaEvolve~\citep{novikov2025alphaevolve}, optimize a closed pass/fail task or a single best scalar score under a fast, faithful verifier.
Compiler wrong-code testing instead requires finding \emph{distinct} bugs (duplicates have zero value) using a sparse, delayed, UB-prone check: naive offloading cuts builders off from timely hit and UB repair feedback, while rewarding unverified findings (partial credit for uncertain reviews or raw pass keys) triggers \emph{UB generator reward hacking} (\cref{app:ub-hacking}), a form of proxy reward overoptimization~\citep{gao2023scaling} in which sustained search pressure against a leaky proxy degrades true validity.}

\paragraph{\tool.}
\uthought{To address these failures, we formulate joint agent--worker orchestration as a conceptual two-level problem (\cref{sec:formulation}) and present \tool, our decoupled compiler-testing framework (\cref{sec:framework}).
\tool restricts LLM sessions to authoring and repairing targeted test generators while coordinating a background CPU worker pool through three mechanisms:
(1)~\emph{soft-doubling Thompson Sampling} with validity-gated scheduling, which screens heavy-tailed generators quickly without permanently stopping rare top-yielding ones;
(2)~\emph{event-triggered instant callbacks}, which keep the $\approx 98\%$ routine \texttt{SAME} runs (where \texttt{-O0} and \texttt{-O3} produce identical output) silently on background workers while immediately returning hit and UB failures to short-context builders; and
(3)~a \emph{four-level lazy online deduplicator}, which groups live findings strictly offline and cuts deduplication compilations by 65\%.
Across 53 paired dual-rater GCC runs (90.5\%--94.7\% blind Claude + Codex agreement; \cref{fig:paradox-funnel}b), decoupled short-context runs (\tool and \texttt{FARM-Base}, $\sim$35K median context) consistently cut per-run LLM cost by 42\%--49\% compared to \texttt{Standalone} ($\sim$202K--228K context).
Under hybrid L3 deduplication (exact first-failing commit for in-bank regressions and earliest failing release plus pass for pre-bank bugs) across all eight paired 6-core blocks, 6-core \tool finds $2.27\times$ more distinct valid bug groups than \texttt{Standalone} (8.50 vs.\ 3.75/run; two-sided paired sign-flip $p=0.047$).
In our primary 16-run strict valid-only, hard-pinned physical-core study (Blocks~5--8), 6-core \tool leads every arm in hybrid-L3 groups (10.50 vs.\ 8.00 for \texttt{FARM-Base} and 3.50 for \texttt{Standalone}), cross-run union (40 vs.\ 26 and 12; 13 vs.\ 6 and 5 exact post-2024 commits), dual-rater validity (68.0\% vs.\ 63.3\% and 41.2\%), and cost per group (\$3.24 vs.\ \$3.99 and \$18.00; $5.56\times$ cheaper than \texttt{Standalone}, $4.34\times$--$8.22\times$ across every leave-one-block-out check).
Sweeping both sides of resource co-allocation, hard-pinning 6 vs.\ 2 physical cores doubled hybrid-L3 mean yield across all four blocks (elasticity 0.63, 95\% CI 0.28--1.42; masked by thread-only concurrency ablations), while sweeping builder count from 1 to 3 to 6 on 6 fixed cores (Blocks~9--11) scaled mean yield from 5.00 to 10.33 to 13.67 (elasticity 0.56) and revealed a monotonic $2.2\times$ drop in cost per group as the core-to-builder ratio rises from 0.67 (\$5.27) to 6.0 (\$2.35, $7.7\times$ cheaper than \texttt{Standalone}).}

\paragraph{Contributions.}
\begin{itemize}\setlength{\itemsep}{0pt}
  \item \uthought{\textbf{Problem framing and failure analysis:} we characterize how \emph{agent + CPU} bug discovery differs from both classic fuzzing and purely agentic benchmarks, document the throughput paradox and \emph{UB generator reward hacking}, and distill four empirical design principles (\cref{sec:motivation,sec:formulation,app:ub-hacking}).}
  \item \uthought{\textbf{\tool: a decoupled agentic bug-detection framework:} an outer-agent / inner-worker system combining (i)~\emph{soft-doubling Thompson Sampling} with validity-gated scheduling, (ii)~\emph{event-triggered instant callbacks} to short-context builders, and (iii)~\emph{four-level lazy online deduplication} cutting deduplication compilations by 65\% and time by $1.94\times$--$4.56\times$ (\cref{sec:framework,app:four-level}).}
  \item \uthought{\textbf{Controlled empirical study and methodological lessons:} across 140 motivating sessions, a 99-run factorial ablation, a 661-generator audit, a 728-generator offline replay, and 53 paired dual-rater runs (90.5\%--94.7\% blind agreement; \cref{sec:evaluation}), we establish statistically significant gains under hybrid L3 deduplication ($p=0.047$ across eight paired 6-core blocks), show that strict valid-only 6-core \tool outperforms both \texttt{FARM-Base} and \texttt{Standalone} on every aggregate metric (\$3.24 vs.\ \$3.99 and \$18.00 per hybrid-L3 group), and empirically characterize joint physical-core and builder-count co-allocation (lowering cost per group monotonically from \$5.27 to \$2.35 across core-to-builder ratios 0.67--6.0).}
  \item \textbf{Real-world impact across compilers and solvers:} across our broader research project (including earlier agent setups without the daemon for most smart-contract and SMT reports; \cref{sec:extension}), our agents uncovered bugs that we reviewed and filed as \textbf{218 real-world bug reports} (\textbf{156 confirmed, 68 fixed} upstream as of December 21, 2026): 107 GCC silent wrong-code reports (87 confirmed, 36 fixed; 58\% in GCC's top two priority tiers, P1/P2, vs.\ 19\% for other recent GCC reports) plus 111 reports across LLVM/Clang (71; 15 fixed), the formally verified C compiler CompCert (3; 2 fixed), smart-contract compilers (\texttt{solx}, \texttt{solc}, Vyper; 26 total, 12 fixed), and SMT solvers (Z3, cvc5; 11 total, 3 fixed) (\cref{sec:bg-prior,sec:extension}).
\end{itemize}

\section{Related Work}\label{sec:related}

We position \tool against two closely related lines of work: automated compiler testing and agentic fuzzing / harness optimization (we contrast classical fuzzing and LLM resource-allocation formulations directly when building our model in \cref{sec:formulation}).

\subsection{Compiler Testing and Empirical Context}\label{sec:bg-prior}

\paragraph{Generation- and mutation-based compiler testing.}
Random generators such as Csmith~\citep{yang2011csmith}, YARPGen~\citep{livinskii2020yarpgen,livinskii2023loops}, and CsmithEdge~\citep{evenmendoza2022csmithedge} synthesize UB-free (or sanitizer-checked) C programs for differential testing, with domain extensions to GPU~\citep{lidbury2015manycore,donaldson2017shader} and deep-learning compilers~\citep{liu2023nnsmith}; \citet{chen2020survey} survey this line.
Mutation-based fuzzers instead transform existing seeds: Equivalence Modulo Inputs (EMI)~\citep{le2014emi}, Athena~\citep{le2015athena}, and Hermes~\citep{sun2016hermes} construct input-equivalent variants, while GrayC~\citep{evenmendoza2023grayc}, Creal~\citep{li2024creal}, and Kitten~\citep{xie2025kitten} apply coverage-guided or tree-level mutations (with analogous mutation engines for SMT solvers~\citep{winterer2020fusion,winterer2020typeaware}).
Formal verification approaches such as CompCert~\citep{leroy2009compcert} and Alive2~\citep{lopes2021alive2} prove transformations sound but require formal semantics, whereas differential testing needs only two compiler builds.
Because fixed generators eventually saturate on mature compilers (\cref{sec:finding1}), \tool lets LLM agents synthesize new targeted generators on the fly.

\paragraph{LLM-based compiler testing and comparison with past bug lists.}
Early learned generators such as DeepSmith~\citep{cummins2018deepsmith} were followed by LLM-assisted fuzzers: MetaMut~\citep{ou2024metamut} writes mutators, Fuzz4All~\citep{xia2024fuzz4all} generates and mutates programs across languages, WhiteFox~\citep{yang2024whitefox} combines multi-agent white-box analysis with execution feedback and Thompson Sampling, LegoFuzz~\citep{ni2025legofuzz} decouples LLM-authored function databases from fast non-LLM fuzzing, and RL--LLMfuzzer~\citep{li2026rlllmfuzzer} uses a multi-armed bandit to separate high-level prompt strategy selection from code generation for GCC and LLVM.
\uthought{Whereas RL--LLMfuzzer schedules per-prompt strategies, \tool schedules persistent, executable program generators whose yield is heavy-tailed and UB-prone, and studies how invalid feedback distorts resource allocation across the generator pool.}

\Cref{tab:prior} surveys public bug lists of C compiler testing works published since 2022 under uniform counting rules (\cref{app:reports}).
Only 58 of the 261 listed GCC reports (22\%) carry the \texttt{wrong-code} keyword, and among prior LLM-based tools only LegoFuzz exceeds five.
In contrast, our 107 GCC reports are wrong-code miscompilations (87 confirmed, 36 fixed; 58\% P1/P2 priority vs.\ 19\% across other recent GCC reports on our priority-audited subset; \cref{sec:bg-priority}).
\uthought{We report \cref{tab:prior} not to claim superiority over prior techniques, which our agents often reuse, but to establish that coding agents are already capable of finding deep compiler bugs, making cost-effective LLM-CPU co-allocation the central open problem.}

\begin{table}[t]
  \centering
  \caption{GCC and LLVM bug reports of C compiler testing works since 2022 (prior works audited Dec.\ 9, 2026; ours updated Dec.\ 21, 2026). Our 107 GCC reports are all wrong-code miscompilations (87 confirmed, 36 fixed), vs.\ 58 wrong-code reports across all 261 listed GCC reports of earlier works.}
  \label{tab:prior}
  \footnotesize\setlength{\tabcolsep}{4.5pt}
  \begin{tabular}{@{}llcrrrr@{}}
    \toprule
    & & & \multicolumn{2}{c}{GCC} & \multicolumn{2}{c}{LLVM} \\
    \cmidrule(lr){4-5}\cmidrule(l){6-7}
    Work & Venue & LLM & Total (Conf.) & Wrong-code & Total (Conf.) & Wrong-code \\
    \midrule
    CsmithEdge~\citep{evenmendoza2022csmithedge} & EMSE'22 & & 5 (5) & 5 & 1 (n/a) & n/a \\
    YARPGen v2~\citep{livinskii2023loops} & PLDI'23 & & 60 (56) & 31 & 28 (3) & 1 \\
    GrayC~\citep{evenmendoza2023grayc} & ISSTA'23 & & 12 (11) & 0 & 3 (3) & 0 \\
    Creal~\citep{li2024creal} & PLDI'24 & & 59 (n/a) & n/a & 73 (n/a) & n/a \\
    MetaMut~\citep{ou2024metamut} & ASPLOS'24 & \checkmark & 53 (36) & 5 & 81 (44) & 0 \\
    Fuzz4All~\citep{xia2024fuzz4all} & ICSE'24 & \checkmark & 24 (8) & 0 & 27 (24) & 0 \\
    WhiteFox~\citep{yang2024whitefox} & OOPSLA'24 & \checkmark & -- & -- & 2 (1) & 0 \\
    Kitten~\citep{xie2025kitten} & ISSTA'25 & & 84 (81) & 2 & 100 (8) & 0 \\
    LegoFuzz~\citep{ni2025legofuzz} & OOPSLA'25 & \checkmark & 23 (18) & 15 & 43 (40) & 14 \\
    \midrule
    \textbf{This work} & & \checkmark & \textbf{107 (87)} & \textbf{107} & \textbf{71 (44)} & \textbf{49} \\
    \bottomrule
  \end{tabular}

  \smallskip
  \parbox{\linewidth}{\footnotesize Conf.: confirmed (incl.\ fixed). Creal uses paper totals (no public list); Fuzz4All targets C++; older LLVM IDs sit on retired Bugzilla. Reify~\citep{chopra2026reify} also reports 36 wrong-code bugs across GCC and LLVM under a broader definition not directly additive to our strict silent-wrong-code count. Full rules and P1/P2 priority appear in \cref{app:reports}.}
\end{table}

\subsection{Agentic Fuzzing, Program Search, and Harness Optimization}\label{sec:rel-agents}

\paragraph{Agent-synthesized generators, multi-fuzzer scheduling, and verifier-guided search.}
Coding agents~\citep{yao2023react,yang2024sweagent,zhang2024autocoderover,wang2025openhands,xia2025agentless} and LLM testing pipelines~\citep{deng2023titanfuzz,deng2024fuzzgpt,meng2024chatafl,yang2025kernelgpt} solve closed issue-repair tasks or populate fixed fuzzer stages.
Most closely related to \tool's generator-synthesis loop are recent works that let LLMs or coding agents synthesize and evolve executable generators offline from execution: G\textsuperscript{2}FUZZ~\citep{zhang2025g2fuzz} and ELFuzz~\citep{chen2025elfuzz} synthesize and evolve grammar/input generators from feedback to cut LLM cost; Gentoo~\citep{vikram2026gentoo} shows that coding agents can autonomously synthesize predicate-guided input generators; and Gungnir~\citep{zhong2026gungnir} runs a parallel agent-and-background-CPU loop to evolve SQL test generators with witness replay (finding 44 confirmed, 34 fixed database logic bugs).
Other recent agent-driven fuzzers (SWE-Fuzz~\citep{nam2026swefuzz}, FuzzAgent~\citep{lyu2026fuzzagent}, ProteusFuzz~\citep{wei2026proteusfuzz}, GapForge~\citep{zhu2026gapforge}) pair LLM reasoning with coverage/crash fuzzing on large C/C++ targets including GCC and LLVM, while Reify~\citep{chopra2026reify} and AFuzz~\citep{park2026afuzz} target semantic bugs, and FunSearch~\citep{romera2024funsearch} and AlphaEvolve~\citep{novikov2025alphaevolve} pair LLM synthesis with deterministic verifiers.
On the CPU scheduling side, autofz~\citep{fu2023autofz} dynamically allocates CPU time across fixed fuzzers, and Good-UCB~\citep{bubeck2013optimal} studies maximizing distinct discoveries across stochastic sources under a fixed budget.
\uthought{\tool builds directly on this generator-synthesis paradigm rather than claiming agent-authored generators or background execution as new; instead, \tool specifically investigates what happens when costly agent-authored generators, heavy-tailed zero-yield pools, UB-contaminated validity feedback, and online deduplication interact inside one coupled resource-allocation loop, quantifying how unverified rewards distort CPU allocation and how worker concurrency trades off against agent inference cost.}

\paragraph{Automated harness optimization.}
Trace-driven optimizers (including GEPA~\citep{agrawal2026gepa}, AgentDiet~\citep{xiao2026agentdiet}, HarnessFix~\citep{chen2026harnessfix}, AutoSaddler~\citep{park2026autosaddler}, VERSE~\citep{wang2026verse}, AT-AT~\citep{ravichandran2026atat}, HarnessPro~\citep{pan2026harnesspro}, ParetoSaddler~\citep{qian2026paretosaddler}, and DeCAF~\citep{handa2026decaf}) automatically refine prompts, context policies, or multi-agent harnesses from execution traces.
\uthought{\tool shares their goal of systematically engineering agent harnesses and bounding context growth rather than relying on ad-hoc prompting.
Unlike these optimizers, which assume closed benchmarks with immediate, exact pass/fail scores, open-ended compiler testing exhibits sparse, delayed, and UB-prone feedback where zero-bug runs can be normal variance; \tool therefore derives its design from a two-level agent--CPU resource model validated via paired dual-rater trials (\cref{sec:formulation,sec:evaluation}).}

\section{Background: Compiler Miscompilations and Bug Identity}\label{sec:background}

\subsection{Wrong-Code Bugs and Differential Testing}\label{sec:bg-miscompile}\label{sec:target-artifact}

A \emph{miscompilation} (or wrong-code bug) occurs when a compiler silently produces an executable whose behavior disagrees with the source program~\citep{yang2011csmith,le2014emi}.
Without a formal specification, differential testing~\citep{mckeeman1998differential} detects miscompilations by compiling the same program at two optimization levels (here \texttt{-O0} and \texttt{-O3}) and comparing their outputs.
Let $\mathit{run}_c(P, o)$ denote the output of C program $P$ compiled by compiler version $c$ at optimization level $o$, let $\mathit{UB}(P)$ hold if $P$ invokes undefined behavior, and let $\mathit{Det}(P)$ hold if the C standard uniquely determines $P$'s output (excluding unspecified or implementation-defined behavior that permits multiple valid outputs).

\begin{definition}[Wrong-code witness]\label{def:witness}
A program $P$ is a \emph{witness} for compiler $c$, written $\mathit{fails}(P, c)$, if
\[
  \mathit{Det}(P) \;\wedge\; \neg\,\mathit{UB}(P) \;\wedge\; \mathit{run}_c(P, \texttt{-O0}) \neq \mathit{run}_c(P, \texttt{-O3}),
\]
where both binaries exit normally.
\end{definition}

\noindent \uthought{Our target artifact is strictly a self-contained, deterministic, UB-free C witness (\cref{def:witness}) whose \texttt{-O0} and \texttt{-O3} outputs are two different integers}, excluding compiler crashes, rejected valid code, missed optimizations, and prose reports; we refer to the overwhelming majority ($\approx 98\%$ of all executions, 97.5\%--97.9\% across our controlled campaigns, with $>99.7\%$ non-candidate) where \texttt{-O0} and \texttt{-O3} exit normally with identical output as \texttt{SAME} runs.
GCC ranks wrong-code bugs among its highest-severity classes~\citep{gccbugmanagement}.
During testing, witnesses must pass GCC's runtime sanitizers~\citep{serebryany2012asan}; because sanitizers miss certain UB classes (such as strict-aliasing violations or signed overflow in vector extensions~\citep{wang2013optsafe,li2024ubfuzz}), our evaluation adds blind dual-rater validity review (readers interested in scope details can see \cref{app:scope}).

\subsection{Online Bug Identity and Deduplication}\label{sec:bg-identity-overview}\label{sec:target}\label{sec:bg-identity}

\uthought{Establishing that a witness is valid (\cref{def:witness}) is only half the measurement problem: random and agent-driven testing often produce dozens of valid witnesses that all trace back to the \emph{exact same faulty line of compiler code}, so counting raw failures severely overstates progress~\citep{chen2013taming,klees2018evaluating}.
Crucially, deduplication must happen \emph{on the fly} during the live campaign rather than only post hoc: without online bug identity, agents and schedulers repeatedly spend LLM tokens, validity reviews, and CPU cores rediscovering variants of one already-found bug while believing they are making steady progress.}
In retrospective studies, a bug's ground-truth identity is its upstream \emph{fixing commit}~\citep{chen2016empirical,sun2016understanding}, but fixing commits do not exist during a live run and querying online trackers would leak future information.
Following BugLens~\citep{zhou2026buglens}, which uses prebuilt compiler snapshots, cached builds, commit bisection~\citep{zeller1999yesterday}, and optimization-pass localization~\citep{zeller2002dd} for offline deduplication, \tool extends this foundation to live scheduling by organizing four offline signals into a \emph{collision-triggered four-level lazy hash hierarchy} (\cref{sec:fw-bank}): earliest failing release (L1), 16-commit prebuilt snapshot bracket (L2), exact culprit commit (L3), and last specific disabling pass (L4), computing deeper levels only on bucket collisions (cutting compilations by 65\% relative to eager bisection; \cref{app:four-level,app:identity}).
Equipped with this witness definition and deduplicated bug metric, we next study how off-the-shelf coding agents and naive CPU offloading behave on GCC trunk (\cref{sec:motivation}).

\section{Motivating Study: From Standalone Agents to the Throughput Paradox}\label{sec:motivation}

\uthought{Using the witness check and deduplicated bug-identity metric of \cref{sec:background}, we conducted a two-stage empirical study before designing \tool: first running Claude Code alone (42 runs, 140 sessions) to understand why off-the-shelf coding agents waste tokens and CPU time (\cref{sec:finding1,sec:finding2,sec:finding3,sec:finding4,sec:finding5}), and then auditing our initial decoupled prototype (\texttt{FARM-Base}) against a strong standalone baseline (\texttt{Standalone}) under one-hour caching (\cref{sec:finding6,sec:finding7}); \cref{app:motivation} provides full details.}

\subsection{Setup}\label{sec:motivation-setup}

\begin{figure}[t]
  \centering
  \includegraphics[width=0.90\linewidth]{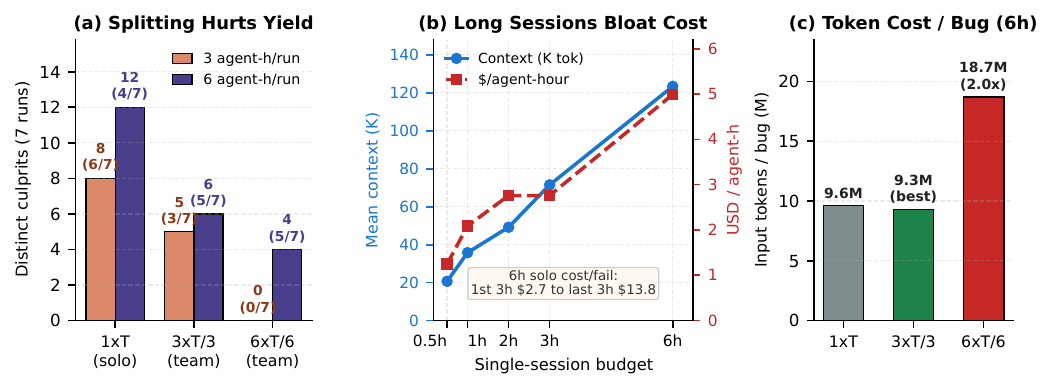}
  \caption{Stage~1 motivating study (42 runs, 140 sessions): \emph{(a)} splitting agent-hours reduces distinct culprits (labels: culprits and runs with a bug out of 7); \emph{(b)} long sessions inflate context and cost; \emph{(c)} 3 agents minimize input tokens per bug under 6 agent-hours.}
  \label{fig:motiv-scaling}
\end{figure}

\paragraph{Task, check, and configurations.}
Each agent receives the wrong-code task of \cref{sec:background} on a frozen GCC~17.0.0 trunk snapshot.
The check accepts a C program only when \texttt{-O0} and \texttt{-O3} exit normally with different outputs and pass GCC's undefined-behavior and address sanitizers plus an uninitialized-local check.
Because a single LLM judge can be biased~\citep{zheng2023judge}, two independent LLM raters judge every accepted \emph{candidate} for remaining undefined behavior, counting it as valid only under blind agreement.
In Stage~1, headless Claude Code sessions (Claude Opus~5.5, medium effort, 2 cores each, Csmith and YARPGen installed) split 3 or 6 agent-hours into $1{\times}T$, $3{\times}T/3$, or $6{\times}T/6$ teams across 7 runs each (42 runs, 140 sessions; \cref{fig:motiv-scaling}).

\subsection{Stage 1: Compute Waste in Off-the-Shelf Coding Agents}\label{sec:motiv-stage1}

\paragraph{Finding 1: Saturated Fuzzers and Emergent Targeted Generators.}\label{sec:finding1}
\uthought{Under our unconstrained five-line Stage~1 prompt (which prescribes no search strategy and offers Csmith and YARPGen on \texttt{PATH}), agents spend 10.4\% of shell time calling those two tools (137 of 140 sessions; \cref{fig:f0}), yet 0 of the 371 valid programs come from them}, matching the exponential cost of finding further bugs with a fixed fuzzer~\citep{boehme2020exponential}.
Instead, \textbf{51 of the 52 bug-finding agents spontaneously chose to write their own targeted program generators} (e.g., for \texttt{\_BitInt} arithmetic or vectorized loops) rather than hand-crafting single test files or relying on random fuzzers.
Writing a parameterized generator reuses one LLM effort across thousands of zero-token CPU runs while keeping generated programs UB-free for specific compiler passes.
\emph{Takeaway:} hide saturated fuzzers and formalize this emergent targeted-generator contract (each generator takes an integer seed and emits one self-contained C program) from the start (\cref{sec:fw-prompts}).

\begin{figure}[t]
  \centering
  \includegraphics[width=0.86\linewidth]{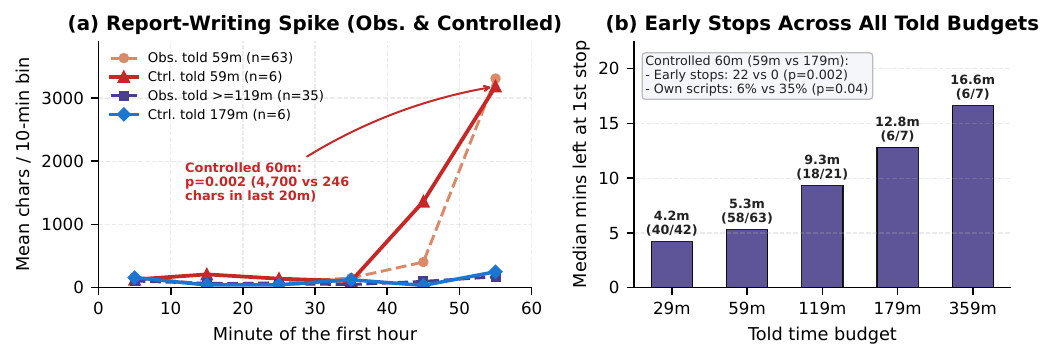}
  \caption{Effect of stating the time budget: \emph{(a)} mean characters per 10-minute bin in observational and controlled 60-minute runs ($p=0.002$); \emph{(b)} median minutes remaining at first stop across all told budgets (labels: minutes and stopped/total sessions).}
  \label{fig:f1}
\end{figure}

\paragraph{Finding 2: Known Budgets Trigger Premature Reporting.}\label{sec:finding2}
\uthought{When told their time budget, agents stop searching near the end to write reports:} sessions told 59~minutes emit $\le 160$ characters per 10-minute window for the first 40~minutes but 3,310 in the final window (\cref{fig:f1}), with 58 of 63 ending early.
In a controlled 60-minute check (6 told 59m vs.\ 6 told 179m), agents told 179m never stopped early (0 vs.\ 22 early stops, $p = 0.002$) and spent 35\% vs.\ 6\% of shell time on their own scripts ($p = 0.04$).
\emph{Takeaway:} never state the budget in the prompt; enforce limits externally via a non-LLM controller and target only C witnesses.

\paragraph{Finding 3: Slow Bisection Causes Redundant Search.}\label{sec:finding3}
Bisecting one GCC failure from source takes a median of 47~minutes, and sandboxed agents without compiler sources cannot bisect at all, producing 39 failing behaviors that collapse to only 16 culprits per run.
\emph{Takeaway:} prebuild a local snapshot bank (1,028 GCC builds spaced 16 commits apart on our frozen trunk, built once in $\sim$6 hours) and feed it into our four-level lazy online bug-identity hierarchy (\cref{sec:bg-identity,app:four-level}), cutting bisection from 14 builds to $\le 10$ prebuilt compiles and $\le 4$ cached builds on collisions.

\paragraph{Finding 4: Costly Waiting and Unbounded Context.}\label{sec:finding4}
\uthought{Agents spend $\sim 90\%$ of wall time waiting on foreground test execution loops.}
Under five-minute prompt caching, each wait exceeding five minutes expires the cache, charging a $1.25\times$ cache-write penalty instead of a $0.05\times$ cache-read rate~\citep{anthropicpricing} across the full active context; meanwhile unbounded sessions grow from 21K tokens (30m) to 123K tokens (6h), raising cost from \$1.25 to \$4.99/agent-hour.
\emph{Takeaway:} offload test execution to a zero-token CPU daemon outside the sandbox and cap builder sessions to bounded context (\cref{sec:fw-session}).

\paragraph{Finding 5: Team Size and Coordination Overhead.}\label{sec:finding5}
With 6 agent-hours per run, 1 agent averages 2.29 distinct bugs, 3 agents 1.29, and 6 agents 0.71; teammates duplicate announced bugs 22 of 23 times~\citep{cemri2025fail}.
Yet 1 agent needs 6 hours of wall time, whereas 3 agents achieve the lowest token cost per bug (9.3M vs.\ 9.6M for 1 and 18.7M for 6).
\emph{Takeaway:} use 3 builders without peer chatter, letting the daemon deduplicate centrally (\cref{sec:fw-bank}).

\subsection{Stage 2: Failure Modes of Naive CPU Offloading}\label{sec:motiv-stage2}

\begin{figure}[t]
  \centering
  \includegraphics[width=0.86\linewidth]{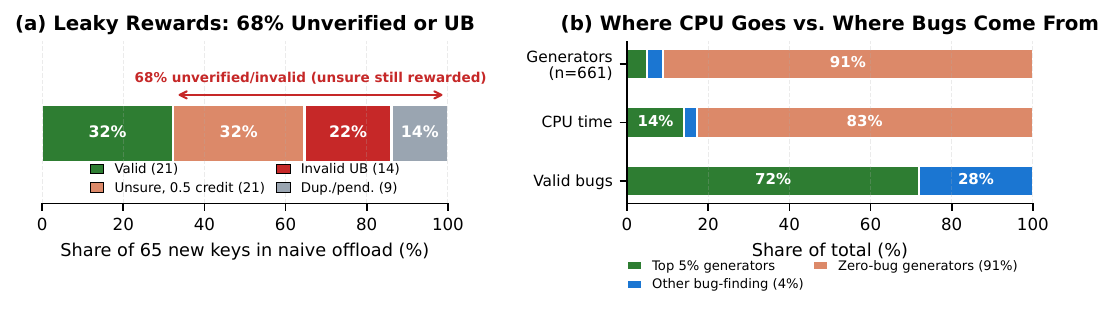}
  \caption{Stage~2 trace audit of why naive CPU offloading fails: \emph{(a)} 68\% of 65 new keys were unverified or invalid, yet awarding 0.5 credit to uncertain (\texttt{unsure}) verdicts let unconfirmed keys match valid bugs; \emph{(b)} across 661 authored generators, 91\% find zero valid bugs yet consume 83\% of CPU time, while the top 5\% yield 72\% of valid bugs.}
  \label{fig:stage2-audit}
\end{figure}

\uthought{Applying Findings 1--5 yielded our decoupled baseline (\texttt{FARM-Base}), which saved cache cost under five-minute caching (\cref{app:legacy-farm}).
However, comparing \texttt{FARM-Base} against \texttt{Standalone} under one-hour caching exposed the throughput paradox (\cref{fig:paradox-funnel}a): $3.6\times$ more candidates at lower token cost, yet fewer valid bugs as validity fell from 68\% to 22\%.
Trace audits (\cref{fig:stage2-audit}) isolated two root causes:}

\paragraph{Finding 6: UB Reward Hacking and Heavy-Tailed Waste.}\label{sec:finding6}
\uthought{First, \emph{UB generator reward hacking} (\cref{fig:stage2-audit}a, \cref{app:ub-hacking}): sanitizer-escaping UB is far easier to trigger than a real miscompilation.
Our online validity gate classifies each new bug family as \texttt{valid}, \texttt{unsure} (borderline or unresolved UB), or \texttt{invalid}.
In \texttt{FARM-Base}, giving borderline \texttt{unsure} reviews 0.5 scheduler credit let \texttt{unsure} keys claim 32\% of all new keys (tying confirmed valid bugs at 21/65) and hijack CPU share (in an earlier un-gated trial, one UB generator produced 11/11 invalid candidates).
Second, \emph{extreme heavy tails} (\cref{fig:stage2-audit}b, \cref{fig:heavytail-replay}): 91\% of generators find zero valid bugs yet consume 83\% of CPU time, while the top 5\% yield 72\% of valid bugs, so flat 40-program warmup wastes early CPU whereas naive hard stopping kills rare top-yielding generators.}
\emph{Takeaway:} screen generators with \emph{Soft-Doubling Thompson Sampling} (no permanent hard kill) and strict validity gating.

\paragraph{Finding 7: Missing Builder Feedback.}\label{sec:finding7}
\uthought{Resetting standalone Claude Code every 30 minutes still kept validity high at 54.3\%, ruling out 200K continuous context as the cause.
Instead, trace audits exposed a $20\times$ feedback gap (\cref{fig:coupling-context}): standalone agents directly observed 59.4K oracle runs, whereas \texttt{FARM-Base} builders saw only 2.9K--3.6K and received repair tasks in just 8\%--16\% of sessions.}
\emph{Takeaway:} keep routine \texttt{SAME} runs ($\approx 98\%$) silently on CPUs, and send hit or UB failures straight back to the builder via \emph{event-triggered instant callbacks} (\cref{sec:fw-v2opt}).

\uthought{\textbf{From empirical findings to problem formulation and system design.}
Each finding above directly motivates a design principle in \cref{sec:formulation} and a concrete module or engineering optimization in \tool (\cref{sec:framework}): Findings~1--2 motivate targeted-generator contracts and budget-blind external control; Finding~3 motivates offline prebuilt snapshots and four-level lazy deduplication; Findings~4--5 motivate zero-token CPU offloading, bounded experiment sessions, and a three-builder team; and Findings~6--7 motivate Soft-Doubling Thompson Sampling, strict validity gating, and event-triggered builder callbacks.}

\section{Problem Formulation: Joint Agent and CPU Resource Allocation}\label{sec:formulation}

\uthought{A natural starting point for formulating compiler bug discovery is classical species-sampling and multi-source discovery~\citep{boehme2018stads,boehme2020exponential,bubeck2013optimal}.
In that standard setting, a fixed pool of generators $g_1,\dots,g_M$ is given in advance, each generator $g_i$ defines a finite set of reachable bugs $S_i$ sampled without replacement (so its marginal discovery rate decays exponentially with executions $n_i$), and a single-level CPU scheduler allocates $n_i$ executions within a core-time budget $\sum_i n_i c_i \le W \cdot T$ to maximize the expected number of distinct bugs $\mathbb{E}\bigl[\bigl|\bigcup_{i=1}^{M} \mathcal{D}(g_i, n_i)\bigr|\bigr]$.}

\uthought{In LLM-driven compiler testing, however, three findings from \cref{sec:motivation} require extending this CPU-only model into a coupled two-level formulation.
First, the generator pool is neither fixed nor free: $K$ LLM agents spend a finite token budget $B$ to write new generators on the fly, yielding a heavily skewed pool where most generators find zero bugs while a tiny fraction yield the majority (\cref{fig:stage2-audit}b).
Second, a generator's validity rate is not fixed: it improves as the builder fixes UB patterns using oracle feedback, creating a feedback trade-off between sending routine \texttt{SAME} runs ($\eta_{\mathrm{same}}$, which bloat context and cost) and sending rare hit or UB events ($\eta_{\mathrm{event}}$, which drive repair).
Third, because UB that slips past sanitizers fires indefinitely while real bugs inside a generator run out, the objective must count only \emph{valid} distinct bugs $\mathcal{D}_{\mathrm{valid}}$ rather than unverified signals that invite reward hacking~\citep{gao2023scaling} (\cref{fig:stage2-audit}a).
\Cref{sec:form-objective} formalizes this two-level problem and derives four design principles from it.}

\subsection{Bi-Level Formulation and Four Design Principles}\label{sec:form-objective}

\uthought{Over a campaign of duration $T$ with $K$ LLM agents (token budget $B$) and $W$ background CPU workers executing $M$ authored generators $g_1,\dots,g_M$ (where $c_i$ is the mean CPU time per execution of $g_i$), \tool conceptually maximizes expected distinct valid bugs within both compute budgets:}
\begin{equation}\label{eq:joint-opt}
\max_{\{K,\, W,\, M,\, n_i,\, \eta_{\mathrm{same}},\, \eta_{\mathrm{event}}\}} \;\mathbb{E}\!\left[\,\left|\bigcup_{i=1}^{M} \mathcal{D}_{\mathrm{valid}}(g_i, n_i)\right|\,\right]
\quad\text{s.t.}\quad
\sum_{i=1}^{M} n_i c_i \le W \cdot T, \;\; C_{\mathrm{LLM}} \le B.
\end{equation}
\uthought{Two empirical dynamics govern this conceptual formulation.
First, the authored generator pool is heavily skewed and saturates locally: most generators produce zero valid bugs (91\% in \cref{fig:stage2-audit}b) while the top 5\% yield 72\% of all valid bugs, and within any single generator, marginal bug discovery slows down as its reachable bugs are exhausted without replacement.
Second, total LLM token cost comprises generator authoring $C_{\mathrm{author}}(M)$ plus oracle feedback, which splits sharply between routine \texttt{SAME} executions ($N_{\mathrm{same}}$, $\approx 98\%$ of oracle runs, at per-event polling cost $c_{\mathrm{poll}}$) and rare hit or UB events ($N_{\mathrm{event}}$, at per-event refinement cost $c_{\mathrm{ref}}$):}
\begin{equation}\label{eq:outer-coupling}
C_{\mathrm{LLM}} = C_{\mathrm{author}}(M) + c_{\mathrm{poll}}\,\eta_{\mathrm{same}} N_{\mathrm{same}} + c_{\mathrm{ref}}\,\eta_{\mathrm{event}} N_{\mathrm{event}}.
\end{equation}
\uthought{Rather than assuming unobservable parametric distributions or chasing a brittle closed-form optimum, we use \cref{eq:joint-opt,eq:outer-coupling} to expose the main decision levers and set their behavior directly from the measurements in \cref{sec:motivation}.
This keeps a clean allocation framework while grounding every design choice in observed compiler-testing data, yielding four design principles for \tool:}

\newcommand{\designrule}[1]{\par\smallskip\noindent\hspace*{0.4em}\textcolor{linkblue}{\vrule width 2pt}\hspace{6pt}\parbox{\dimexpr\linewidth-0.4em-8pt}{\small\textbf{Design rule:} #1}\par\medskip}

\par\smallskip\noindent\uthought{\textbf{Principle 1: Allocating runs $n_i$ under $\sum_i n_i c_i \le W \cdot T$ (screen fast, never permanently kill winners).}
In \cref{eq:joint-opt}, the scheduler must split limited CPU time $W \cdot T$ across generators $g_1,\dots,g_M$.
Because 91\% of authored generators find zero valid bugs (consuming 83\% of CPU time under uniform warmup) while the top 5\% yield 72\% of valid bugs (\cref{fig:stage2-audit}b) and often need thousands of runs to find multiple bugs, a long uniform warmup wastes most of $W \cdot T$ on empty generators, whereas permanently stopping a generator after a brief dry spell cuts off rare top-yielding ones~\citep{luby1993optimal,li2018hyperband}.}
\designrule{Allocate $n_i$ in doubling bursts ($16{\to}32{\to}64$) with gradual decay instead of permanent stopping.}

\noindent\uthought{\textbf{Principle 2: Balancing physical CPU cores $W$ against LLM agents $K$ (avoid starving cheap CPUs along the $W/K$ frontier).}
In \cref{eq:joint-opt}, because CPU compute is roughly two orders of magnitude cheaper than LLM inference ($<\$0.50$ for 6 cores over two hours vs.\ $\$34$ in LLM tokens), starving a multi-builder team of physical cores wastes expensive token budget: hard-pinning a three-builder team to 2 physical cores cuts hybrid-L3 yield in half across all four blocks (5.25 vs.\ 10.50) and raises cost per group by 63\% (\$5.27 vs.\ \$3.24; \cref{sec:eval-rq3}).
At the same time, any fixed generator $g_i$ saturates as its reachable bugs $S_i$ are exhausted~\citep{boehme2018stads,boehme2020exponential}, while both physical-core scaling ($\hat{\beta}_C = +0.63$, 95\% CI $[+0.28, +1.42]$, leaving linear scaling plausible) and builder-count scaling ($\hat{\beta}_A = +0.56$) yield diminishing returns when one resource outpaces the other.
Sustained cost-effective discovery therefore requires keeping enough physical cores per builder ($W/K \ge 2$) so each generator receives deep screening, while tuning $K$ along the cost--throughput frontier (\cref{sec:finding1,sec:finding5,sec:eval-rq3}).}
\designrule{Keep the physical core-to-builder ratio $W/K \ge 2$ (e.g., 6 physical cores for a 1--3 builder team) so cheap CPUs never starve expensive LLM reasoning, using $K$ to trade lower cost per bug against higher wall-clock throughput.}

\noindent\uthought{\textbf{Principle 3: Routing feedback $(\eta_{\mathrm{same}}, \eta_{\mathrm{event}})$ under $C_{\mathrm{LLM}} \le B$ (skip routine runs, return hits immediately).}
In \cref{eq:outer-coupling}, routine \texttt{SAME} runs make up $\approx 98\%$ of oracle calls (97.5\%--97.9\% in our logs, with $<0.3\%$ candidates; $N_{\mathrm{same}} \gg N_{\mathrm{event}}$).
Standalone agents ($\eta_{\mathrm{same}} = \eta_{\mathrm{event}} = 1$) keep validity high but blow up token cost $C_{\mathrm{LLM}}$ and context (\cref{sec:finding4}), whereas naive offloading ($\eta_{\mathrm{same}} \approx 0.03,\; \eta_{\mathrm{event}} \approx 0.10$) lowers $C_{\mathrm{LLM}}$ but leaves builders without repair feedback so validity collapses (\cref{sec:finding7}; \citealp{joulani2013delayed}).
Driving $\eta_{\mathrm{same}} \to 0$ while $\eta_{\mathrm{event}} \to 1$ beats both on cost and validity.}
\designrule{Keep routine \texttt{SAME} runs ($\approx 98\%$) silently on CPUs (using short, budget-free sessions; \cref{sec:finding2}) and send hit or UB failures straight back to the builder that wrote the generator.}

\noindent\uthought{\textbf{Principle 4: Counting only distinct, valid bugs $|\bigcup_i \mathcal{D}_{\mathrm{valid}}(g_i, n_i)|$ (deduplicate online and reward only verified bugs).}
The objective in \cref{eq:joint-opt} counts only \emph{distinct} and \emph{valid} bugs.
Without fast online deduplication, agents repeatedly rediscover variants of the same bug (\cref{sec:finding3}); and if the scheduler rewards unverified findings, UB that slips past sanitizers keeps firing indefinitely while real bugs in $S_i$ run out, letting UB generators take over the CPUs (\cref{fig:stage2-audit}a, \cref{app:ub-hacking}; \citealp{gao2023scaling}).}
\designrule{Combine fast four-level online deduplication with a strict validity gate so only confirmed new valid bugs earn more CPU time.}

\uthought{\Cref{sec:framework} next implements these four derived rules, together with all seven motivating findings, inside the complete architecture of \tool.}

\section{\tool: Co-Allocating Agentic Reasoning and CPU Execution}\label{sec:framework}

This section turns the motivating findings of \cref{sec:motivation} and the four design rules of \cref{sec:formulation} into \tool, a decoupled compiler-testing framework that keeps what LLMs do well (writing and fixing targeted generators) while offloading execution, scheduling, and lazy deduplication to a small zero-token CPU pool (\cref{app:framework} gives implementation details).

\subsection{Architecture Overview}\label{sec:fw-overview}
\begin{figure}[!htb]
  \centering
  \includegraphics[width=0.90\linewidth]{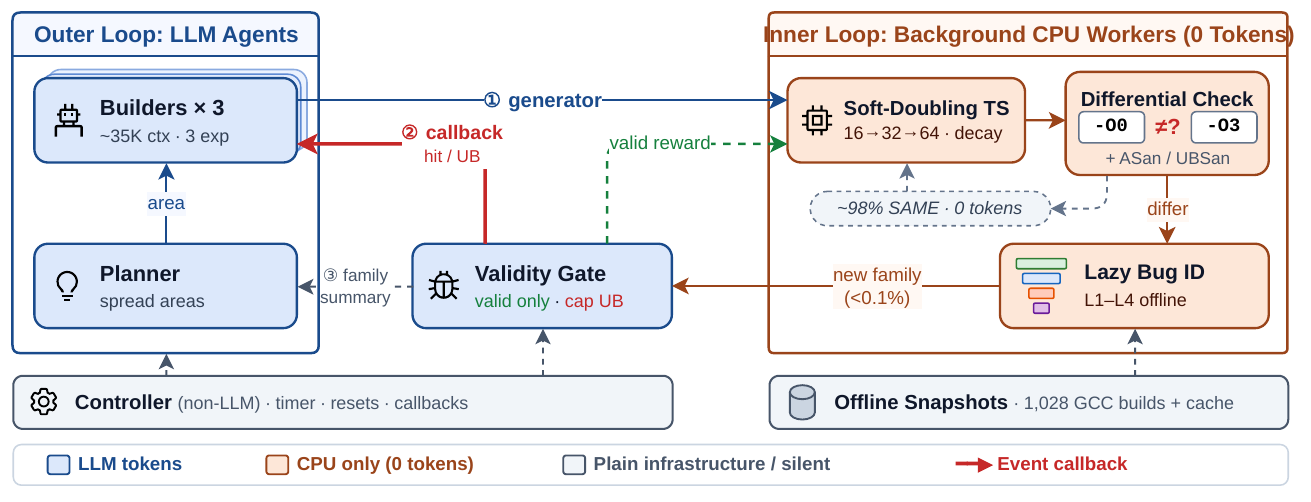}
  \caption{\uthought{Architecture of \tool. Color encodes resource type (blue: LLM tokens; orange: zero-token CPU pool; grey: plain infrastructure). Routine \texttt{SAME} runs ($\approx 98\%$) update the scheduler silently with zero tokens, while verified hits and UB failures trigger an instant callback directly to the owning builder.}}
  \label{fig:framework}
\end{figure}

\Cref{fig:framework} shows \tool's coupled two-loop architecture, color-coded by resource (blue: LLM tokens; orange: zero-token CPU execution; grey: plain infrastructure).
In the outer loop, agents write and submit targeted generators (\textcircled{1}); in the inner loop, CPU workers run them silently ($\approx 98\%$ \texttt{SAME}), deduplicate diverging failures, and pass only new bug families to the validity gate, which returns instant hit/UB callbacks to builders (\textcircled{2}) and short summaries to the planner (\textcircled{3}).
\uthought{As a one-time offline setup (engineering detail), we prebuild 1,028 GCC snapshots spaced 16 commits apart ($\sim 6$ hours once) and serve a host build cache, avoiding the 47-minute per-bug source bisections of \cref{sec:finding3}.}

\subsection{Outer Loop: Physical-Core Allocation, Short Sessions, and Instant Callbacks}\label{sec:fw-session}\label{sec:fw-prompts}\label{sec:fw-agents}\label{sec:fw-v2opt}
\uthought{At the engineering level, a lightweight planner reads family summaries to spread three independent builders across GCC areas without peer chatter, while a plain non-LLM controller enforces time limits externally so prompts stay budget-free, hides saturated fuzzers Csmith and YARPGen, and gives each builder an optimization-pass inspector and GCC's test suite (\cref{sec:motiv-stage1}).}
Two core design choices govern the outer loop:

\paragraph{Physical-core allocation and bounded experiment sessions.}
Following \emph{Principle~2}, \tool pairs each three-builder team with a dedicated 6-core physical slice ($\approx 2$ cores/builder, evaluated against true 2-core pinning in \cref{sec:eval-rq3}), preventing CPU contention between builders, background execution, and offline bisection while avoiding peer chatter.
To avoid both unbounded context growth (123K--202K tokens in \cref{sec:finding4}) and overly short one-generator sessions (65 sessions/run that exit before seeing feedback), each builder runs an \emph{experiment session} owning one optimization area for up to three generators, then writes a $\le 2\text{K}$-token handoff note ending with \emph{continue} or \emph{stop}.
On \emph{continue}, the controller starts a fresh session with only this note, keeping median context at $\approx 35\text{K}$ tokens while cutting sessions from 65 to 23 per run and substantially reducing token cost with no loss in bugs (\cref{app:eval-rq3}).

\paragraph{Event-triggered instant callbacks.}
Keeping routine \texttt{SAME} runs ($\approx 98\%$) silently on CPUs drives $\eta_{\mathrm{same}} \to 0$ (\emph{Principle~3}), slashing token cost, whereas waiting on a 30-minute planner cycle causes the $20\times$ feedback gap of \cref{sec:finding7}.
\tool closes this gap with \emph{event-triggered instant callbacks} ($\eta_{\mathrm{event}} \to 1$): as soon as a generator produces its first confirmed hit or receives an \texttt{invalid} UB verdict, the controller immediately queues a short refine/fix callback (\textcircled{2}) straight to the builder that wrote it, carrying the concrete witness, pass key, or UB diagnostic.
Builders thus repair UB patterns at the source and deepen productive generators within minutes while paying zero tokens for routine runs.

\subsection{Inner Loop: Soft-Doubling Thompson Sampling}\label{sec:fw-farm}
Because standalone agents spend nearly 90\% of wall time waiting on foreground test execution loops, builders in \tool submit generators asynchronously to the zero-token CPU daemon.
To handle the extreme heavy tail of LLM-authored generators (where 91\% find zero valid bugs yet consume 83\% of CPU time under uniform warmup, while the top 5\% yield 72\%; \cref{sec:finding6}), \tool implements \emph{Soft-Doubling Thompson Sampling} (\emph{Principle~1}).
Each new generator is screened in doubling bursts ($16 \to 32 \to 64$ seeds) so empty generators are skipped quickly; afterward, Thompson Sampling shifts worker share smoothly toward productive generators via exponential soft decay without permanent stopping (an optional decaying $0.25$ short-term candidate bonus used in Blocks~1--4 is disabled in our strict valid-only configuration in Blocks~5--8), ensuring rare top-yielding generators are never killed early.

\subsection{Online Bug Identity and Validity-Gated Scheduling}\label{sec:fw-bank}
\uthought{To approximate the distinct-bug objective of \emph{Principle~4} without slow source builds, the daemon rate-limits new unique candidates into an online triage queue (sampling the first candidates of each generator and then every $k$-th candidate up to a per-generator queue cap) and groups them offline via our \emph{four-level lazy bug-identity hierarchy} (\cref{sec:bg-identity,app:four-level}): a witness stops at the coarsest unoccupied bucket (L1 historical release $\to$ L2 prebuilt 16-commit bracket $\to$ L3 exact commit via $\le 4$ cached host builds $\to$ L4 last disabling pass), refining deeper only on collisions and cutting deduplication compilations by 65\%.}

Everything that drives search counts distinct families rather than raw candidates.
Only the first representative of a newly discovered family enters the LLM validity gate, saving review tokens.
To curb UB generator reward hacking (\cref{app:ub-hacking}), our strict valid-only configuration (Blocks~5--8) credits only confirmed \texttt{valid} families ($1.0$) and sets \texttt{pending}, \texttt{unsure}, \texttt{invalid}, duplicate, and suspect keys strictly to $0.0$ with zero candidate bonus (earlier Blocks~1--4 retained temporary $0.5$ weight on \texttt{pending} keys and a $0.25$ candidate bonus), while marking any generator with $\ge 2$ invalid keys and $0$ valid keys as \emph{suspect} to cap further review spend and trigger an instant UB-repair callback to its builder.
\Cref{sec:fw-negative} summarizes earlier negative design trials that we tested and discarded.

\section{Evaluation}\label{sec:evaluation}

\uthought{We evaluate \tool and our allocation model around five research questions, starting with end-to-end effectiveness, dissecting each design choice through controlled ablations, and testing generalizability beyond GCC:}
\begin{itemize}\setlength{\itemsep}{1pt}
  \item \uthought{\textbf{\rqref{1} (End-to-end performance \& real-world impact):} How does \tool compare against standalone Claude Code and \texttt{FARM-Base} in dual-rater-valid bug groups, validity rate, and LLM cost, and what real-world bugs has our project uncovered?}
  \item \uthought{\textbf{\rqref{2} (Inner-loop scheduling, UB gating, \& component ablations):} How effectively do geometric screening, validity gating, online bug families, and bounded sessions contribute to performance and curb UB reward hacking?}
  \item \uthought{\textbf{\rqref{3} (Joint agent and physical-core co-allocation):} How do hybrid-L3 bug yield and cost efficiency scale when we independently vary hard-pinned physical cores ($W \in \{2, 6\}$) and builder count ($K \in \{1, 3, 6\}$) versus varying only worker threads on a shared 6-core slice?}
  \item \uthought{\textbf{\rqref{4} (Feedback coupling vs.\ context length):} Is outer-loop validity governed by timely builder feedback rather than long continuous context?}
  \item \uthought{\textbf{\rqref{5} (Generalizability beyond GCC):} How effectively does our agentic differential-testing paradigm carry over to other compilers and solvers?}
\end{itemize}

\subsection{Experimental Setup and Unified Metrics}\label{sec:eval-setup}

\paragraph{Target, protocol, and unified dual-rater + L3 commit-bisection metric.}
All 53 new controlled runs (12 diagnostic + 16 worker-concurrency end-to-end Blocks~1--4 + 16 strict valid-only, hard-pinned physical-core end-to-end Blocks~5--8 + 9 builder-count co-allocation sweep Blocks~9--11) test one frozen GCC trunk snapshot under one-hour prompt caching with Claude Code (two hours per run).
Every candidate program from every arm is pooled, stripped of arm identifiers, revalidated against pristine GCC, and grouped into provisional pass-based \emph{bug groups}.
\uthought{Validity of each group's smallest representative program is judged by strict \textbf{dual-rater blind agreement} between two independent model families (Claude Opus~5.5 and Codex\footnote{Throughout this paper, ``Codex'' refers to OpenAI Codex CLI \texttt{v0.169.0} running \texttt{gpt-6.3-astra} at medium reasoning effort.}; binary \texttt{yes}/non-\texttt{yes} agreement was 90.5\% across 148 pairs in the 12-run study, 92.5\% across 241 pairs in Blocks~1--4, 91.5\% across 260 pairs in Blocks~5--8, and 94.7\% across 169 pairs in Blocks~9--11).}
Because pass-only grouping can split one underlying compiler bug across multiple disabling passes, we additionally run offline \textbf{L3 exact single-commit bisection} against our 1,028-snapshot GCC bank on every dual-valid representative across all 53 controlled runs (surfacing 47 unique exact post-2024 GCC culprit commits across the union of all 53 runs): in-bank witnesses are deduplicated by their exact first-failing GCC commit, while pre-bank witnesses (already failing on the oldest 2024 snapshot) are grouped by earliest failing release plus disabling pass.
All discovery timestamps use the appearance time of the actual dual-valid representative program.

\paragraph{Compared systems.}
\uthought{Every arm uses the same model, domain prompts, differential check, and online deduplication tool on a dedicated 6-core CPU slice (or a hard-pinned 2-core slice for our physical-core scaling arm in Blocks~5--8), differing only in agent--worker orchestration:
(1)~\texttt{Standalone} runs three independent Claude Code sessions (no central daemon or planner) executing local test loops continuously for two hours;
(2)~\texttt{Standalone-30m} is identical to \texttt{Standalone} except each session is forcibly reset every 30~minutes (with a handoff summary) to isolate context length from feedback coupling;
(3)~\texttt{FARM-Base} is our initial decoupled framework (3 builders + 1 planner + 6 background workers with uniform 40-program warmup and 0.5 credit for \texttt{unsure} verdicts);
(4)~\texttt{FARM-Screen} replaces flat warmup and \texttt{unsure} credit with geometric-doubling screening, \texttt{unsure=0} gating, and hard retirement (tested at 2 and 6 background workers); and
(5)~\tool (tested at 2 and 6 background workers) combines soft-doubling Thompson Sampling without hard retirement, \texttt{unsure=0} validity gating, and event-triggered builder callbacks (\cref{sec:fw-v2opt}).}

\paragraph{Budget and cost accounting.}
\uthought{All dollar figures reported in the main text are reproducible \emph{Anthropic API list-price equivalents} computed from logged token counts~\citep{anthropicpricing}, pricing one-hour prompt-cache writes at the official \$8/MTok list rate (CPU compute adds $<\$0.50$ per two-hour run, $<2\%$ of token spend).
Under a flat-rate Anthropic Max subscription (\$100--\$200/month), effective out-of-pocket cost is roughly $5\times$--$10\times$ lower ($\approx\$3$--\$6 per two-hour \tool run; full breakdown in \cref{app:cost-accounting}).}

\subsection{RQ1: End-to-End Performance and Real-World Impact}\label{sec:eval-rq1}

\begin{table}[t]
  \centering
  \caption{\uthought{Primary end-to-end paired comparison (Blocks~5--8: 4 arms $\times$ 4 blocks = 16 runs, 120\,min/run, hard-pinned physical cores, strict valid-only \tool, 91.5\% blind Claude + Codex agreement across 260 pairs), reporting pass-based dual-valid groups and exact L3 commit-bisected roots.}}
  \label{tab:route2-main}
  \footnotesize\setlength{\tabcolsep}{3.8pt}
  \begin{tabular}{@{}lrrrrrrr@{}}
    \toprule
    \textbf{System (Pinned Cores)} & \textbf{Pass Mean (U)} & \textbf{L3 Mean (U, Com.)} & \textbf{Valid} & \textbf{Med.\ Ctx}$^b$ & \textbf{Cost} & \textbf{Pass \$/G} & \textbf{L3 \$/Bug} \\
    \midrule
    \texttt{FARM} (6c, strict)$^a$ & \textbf{17.00 (50)} & \textbf{10.50 (40, 13)} & \textbf{68.0\%} & 35.7K & \$34.02 & \textbf{\$2.00} & \textbf{\$3.24} \\
    \texttt{FARM-Base} (6c) & 12.50 (35) & 8.00 (26, 6) & 63.3\% & 36.0K & \$31.95 & \$2.56 & \$3.99 \\
    \texttt{FARM} (2c, strict)$^a$ & 6.00 (18) & 5.25 (17, 5) & 51.1\% & \textbf{34.7K} & \textbf{\$27.67} & \$4.61 & \$5.27 \\
    \texttt{Standalone} (6c) & 3.50 (9) & 3.50 (12, 5) & 41.2\% & 227.6K & \$63.01 & \$18.00 & \$18.00 \\
    \bottomrule
  \end{tabular}

  \smallskip
  \parbox{\linewidth}{\footnotesize $^a$Strict valid-only \texttt{FARM} (\texttt{unsure=0}, \texttt{pending=0}, zero unverified candidate bonus, Soft-Doubling TS, event callbacks), with entire process tree hard-pinned to 2 or 6 physical cores. $^b$Median active context (tokens). Per-block L3 counts: \texttt{FARM} 6c \texttt{[6,13,9,14]}, \texttt{FARM-Base} \texttt{[3,17,1,11]}, \texttt{FARM} 2c \texttt{[1,3,7,10]}, \texttt{Standalone} \texttt{[6,4,1,3]} (pass-based: \texttt{[13,22,12,21]}, \texttt{[3,28,1,18]}, \texttt{[2,3,7,12]}, \texttt{[6,4,1,3]}). Earlier Blocks~1--4 (worker-concurrency study on 6-core slices, 92.5\% agreement) yielded L3 means 9.75 (\texttt{FARM} 2w, U=34, \$2.84/bug), 7.75 (\texttt{FARM-Base}, U=24, \$3.93/bug), 6.50 (\texttt{FARM} 6w, U=22, \$4.71/bug), and 4.00 (\texttt{Standalone}, U=13, \$13.16/bug).}
\end{table}

\begin{figure}[t]
  \centering
  \includegraphics[width=0.88\linewidth]{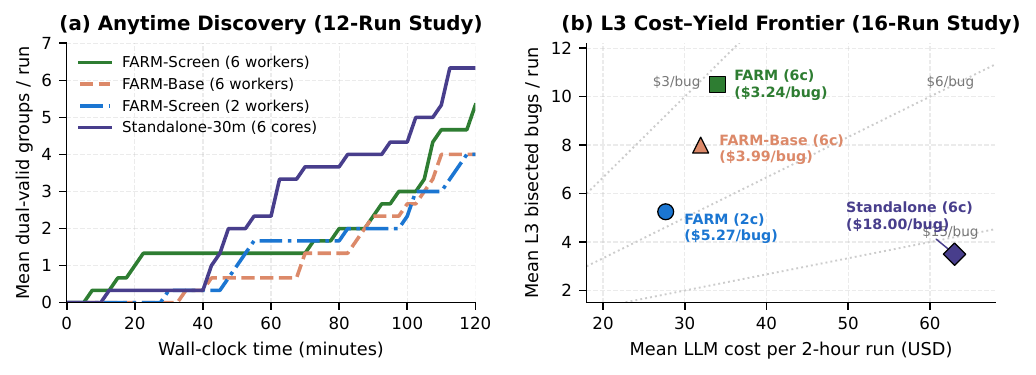}
  \caption{\uthought{Dual-rater dynamics and cost--yield frontier. (a)~Cumulative dual-valid bug groups over 120\,min (by actual representative timestamp) in our 12-run diagnostic study. (b)~Cost--yield frontier from our 16-run end-to-end study with constant cost-per-group lines.}}
  \label{fig:anytime-pareto}
\end{figure}

\uthought{\Cref{tab:route2-main} and \cref{fig:anytime-pareto}b report our primary 4-block (16-run) hard-pinned physical-core study (Blocks~5--8: 5,172 revalidated candidates, 91.5\% dual-rater agreement across 260 pairs, 67 global hybrid-L3 groups including 24 exact post-2024 GCC first-failing commits; total \$8/MTok-corrected run spend \$626.60; per-run breakdown in \cref{tab:v4-per-run}), alongside our earlier Blocks~1--4 worker-concurrency study (2,678 candidates, 92.5\% agreement, 17 exact commits).
Four findings emerge:}

\uthought{First, \textbf{strict valid-only 6-core \tool outperforms all baselines across every aggregate metric without outlier dependence}: across Blocks~5--8, \texttt{FARM} (6c) kept median active context at 35.7K tokens (vs.\ 227.6K for \texttt{Standalone}), cut per-run LLM cost by 46\% (\$34.02 vs.\ \$63.01), achieved the highest dual-rater validity (68.0\% vs.\ 41.2\%), and found $3.00\times$ more L3 commit-bisected bugs per run (10.50 vs.\ 3.50; cross-run union 40 vs.\ 12; exact post-2024 culprit commits 13 vs.\ 5) at \textbf{\$3.24 vs.\ \$18.00 per bisected bug ($5.56\times$ cheaper)}.
Crucially, every single block was productive (\texttt{[6,13,9,14]} L3 bugs; \texttt{[13,22,12,21]} pass groups): dropping \emph{any} single block still leaves \texttt{FARM} (6c) \textbf{$4.34\times$--$8.22\times$ cheaper per L3 bug} than \texttt{Standalone}.
Even hard-pinned to just 2 physical cores, \texttt{FARM} (2c) still outperformed 6-core \texttt{Standalone} in both L3 yield (5.25 vs.\ 3.50; union 17 vs.\ 12) and cost efficiency (\$5.27 vs.\ \$18.00, $3.42\times$ cheaper).}

\uthought{Second, \textbf{pooling all eight paired 6-core blocks ($n=8$, Blocks~1--8) establishes statistical significance without arm cherry-picking}: comparing 6-core \tool (Blocks~1--4 6w + Blocks~5--8 strict 6c) directly against 6-core \texttt{Standalone} across all eight blocks yields \textbf{8.50 vs.\ 3.75} L3 commit-bisected bugs/run ($2.27\times$ higher; paired differences \texttt{[+7,-5,+2,+6,0,+9,+8,+11]}, 6 wins, 1 tie, 1 loss), reaching significance under a two-sided exact paired sign-flip test (\textbf{$p = 0.0469$}).
\texttt{FARM-Base} (6c) also significantly exceeded \texttt{Standalone} across all eight blocks (mean 7.88 vs.\ 3.75, 6/1/1, $p = 0.0469$).}

\uthought{Third, \textbf{strict valid-only reward gating yields consistent gains over \texttt{FARM-Base}}: in Blocks~1--4, where pending keys still received 0.5 credit and candidate bonuses remained active, \texttt{FARM} (2w) trailed \texttt{FARM-Base} on pass-based counts (12.00 vs.\ 13.00) and led only after hybrid-L3 deduplication (9.75 vs.\ 7.75), while \texttt{FARM} (6w) trailed \texttt{FARM-Base} on both metrics (8.00 vs.\ 13.00 pass; 6.50 vs.\ 7.75 hybrid-L3).
Once we enforced strict valid-only rewards (\texttt{unsure=0}, \texttt{pending=0}, zero unverified candidate bonus) in Blocks~5--8, 6-core \tool beat 6-core \texttt{FARM-Base} in 3/4 blocks and on \emph{every} aggregate metric: $+31.3\%$ higher L3 mean (10.50 vs.\ 8.00), $+53.8\%$ larger L3 union (40 vs.\ 26), $2.17\times$ more exact post-2024 culprit commits (13 vs.\ 6), higher validity (68.0\% vs.\ 63.3\%), lower cost per L3 bug (\$3.24 vs.\ \$3.99), and far tighter worst-case stability (minimum 6 vs.\ 1 L3 bug per run).}

\uthought{Fourth, \textbf{exact L3 commit bisection is essential because pass-level grouping severely overcounts fan-out bugs}: across Blocks~1--4 and 5--8, a single GCC regression (\texttt{8b0e43d7ec8}, ``Handle \texttt{VIEW\_CONVERT\_EXPR} for non-floats'') repeatedly fanned out across $>15$ distinct disabling passes (40 of 73 in-bank witnesses in Blocks~1--4 alone), inflating \texttt{FARM-Base}'s Block~4 count from 12 to 27 and Block~6 count from 17 to 28.
Reporting exact L3 commit-bisected roots eliminates this pass-splitting artifact while preserving \tool's advantage across every arm.}

\paragraph{Real-world compiler bug impact.}
Across our broader research project (43 reports directly from full \tool and 175 from earlier agent prototypes; exact per-target provenance in \cref{tab:extension}), our agents uncovered bugs that we reviewed and submitted as \textbf{218 real-world bug reports} (\textbf{156 confirmed, 68 fixed}, 38 pending, and 24 duplicate/not-planned as of December~21, 2026): 107 GCC wrong-code reports (87 confirmed, 36 fixed; including 36 from full \tool with 29 confirmed, 12 fixed, and only 2 duplicates) plus 111 reports across LLVM/Clang, CompCert, Solidity compilers, and SMT solvers.

\finding{Answer to RQ1 (End-to-End Performance)}{Across all eight paired 6-core end-to-end blocks ($n=8$), 6-core \tool discovers $2.27\times$ more L3 commit-bisected bugs than \texttt{Standalone} (8.50 vs.\ 3.75/run, two-sided sign-flip $p=0.047$) while cutting per-run LLM cost by 42\%--49\%. In our 16-run strict valid-only, hard-pinned physical-core study (Blocks~5--8), 6-core \tool leads every arm in L3 mean (10.50 vs.\ 8.00 for \texttt{FARM-Base} and 3.50 for \texttt{Standalone}), L3 union (40 vs.\ 26 and 12; 13 vs.\ 6 and 5 exact post-2024 culprit commits), validity (68.0\%), and cost per bug (\$3.24 vs.\ \$3.99 and \$18.00; $5.56\times$ cheaper than \texttt{Standalone}, $4.34\times$--$8.22\times$ across every leave-one-block-out check).}

\subsection{RQ2: Inner-Loop Scheduling, UB Gating, and Component Ablations}\label{sec:eval-rq2}

\begin{figure}[t]
  \centering
  \includegraphics[width=0.88\linewidth]{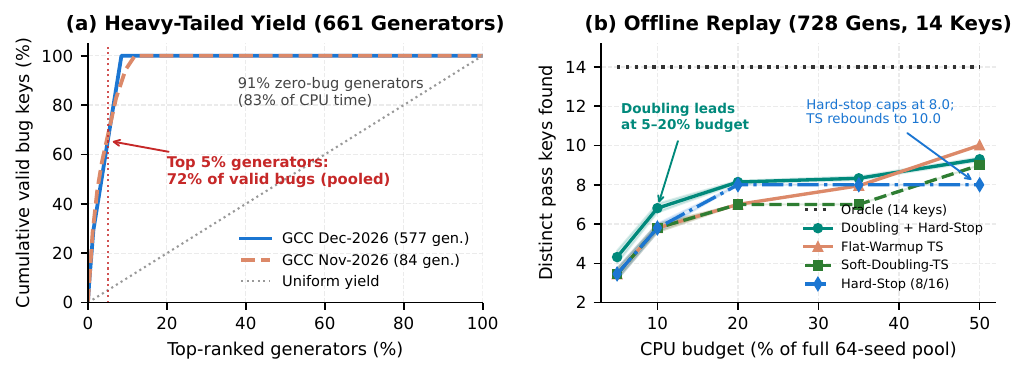}
  \caption{\uthought{Inner-loop heavy tails and offline replay. (a)~Across 661 LLM generators (577 Dec.\ 2026 + 84 Nov.\ 2026), 91\% pooled yield zero valid keys while the top 5\% produce 72\% of all valid keys. (b)~Offline replay on 728 real generators (46,592 GCC runs, 14 distinct pass keys, 100 permutations, 95\% CI): geometric doubling leads at 5\%--20\% CPU while hard retirement plateaus at 8.0 keys and non-retiring Thompson Sampling rebounds to 10.0.}}
  \label{fig:heavytail-replay}
\end{figure}

\paragraph{Offline trace replay (728 generators $\times$ 64 seeds).}
\uthought{We pre-evaluated all 728 saved LLM generators from our 16-run study across 64 seeds each (46,592 real GCC oracle executions, 166 unique candidates, 14 distinct last-disabling pass keys) and replayed four competing inner-loop schedulers over 100 random permutations (\cref{fig:heavytail-replay}b): \emph{Flat-Warmup TS} (\texttt{FARM-Base}'s 40-program warmup with Thompson Sampling), \emph{Hard-Stop (8/16)} (retiring any generator with 0 hits in 8 seeds or 16 seeds without a new key), \emph{Doubling + Hard-Stop} (geometric doubling $16{\to}32{\to}64$ plus hard stopping at 24 non-novel seeds), and \emph{Soft-Doubling-TS} (\tool's geometric doubling with soft exponential decay and no permanent retirement).
In this pool, 94.2\% of generators (686/728) yielded zero reproducible pass keys, and within productive generators only 29.4\% of distinct keys appeared by seed~8 (51.3\% by seed~16, 72.1\% by seed~32, 90.0\% by seed~48).
Consequently, under dynamic arrival, \emph{Doubling + Hard-Stop} led at tight CPU budgets (5\%--20\% of the pool: 4.32 vs.\ 3.45, 6.81 vs.\ 5.80, and 8.14 vs.\ 7.00 keys over \emph{Flat-Warmup TS}), and \emph{Hard-Stop (8/16)} beat \emph{Flat-Warmup TS} in 100/100 paired trials at 20\% CPU (8.00 vs.\ 7.00).
At 50\% CPU, however, hard stopping permanently plateaued at 8.00 keys because early cutoffs killed late-blooming generators, whereas non-retiring \emph{Flat-Warmup TS} (10.01) and \emph{Soft-Doubling-TS} (9.00) continued harvesting new keys.}

\paragraph{Balanced 12-run diagnostic study and heavy-tail audit.}
\Cref{tab:route1-main} reports our balanced 4-arm $\times$ 3-block dual-rater diagnostic study (all on 6-core slices).
\uthought{Replacing flat warmup and permanent 0.5 credit for \texttt{unsure} reviews with geometric-doubling screening and \texttt{unsure=0} gating (\texttt{FARM-Screen}, 6 workers) improved over \texttt{FARM-Base} in this 3-block sample: $+33.3\%$ higher mean dual-valid groups (5.33 vs.\ 4.00), lower variance (\texttt{[6,5,5]} vs.\ \texttt{[8,1,3]}), faster time to first dual-valid representative (13.0 vs.\ 52.6\,min), higher validity (35.6\% vs.\ 31.6\%), and lower cost per valid group (\$6.34 vs.\ \$6.77).
Critically, strict dual rating exposed UB reward hacking in \texttt{FARM-Base}: on Blocks~1--2, 44\% of \texttt{FARM-Base}'s single-rater groups were rejected by the second rater (16 $\to$ 9), whereas 100\% of \texttt{FARM-Screen}'s groups across both worker configurations survived (16 $\to$ 16; 11 $\to$ 11 at 6w and 5 $\to$ 5 at 2w; \cref{app:ub-hacking}).}

\uthought{Auditing all 661 real generators across both campaigns exposed extreme heavy tails (\cref{fig:heavytail-replay}a): 88.1\%--91.5\% found zero valid keys (91\% pooled, consuming 83\% of CPU), while the top 5\% produced 72\% of all valid keys pooled (65.5\%--65.7\% per campaign, up to 10 valid keys in one generator).
In \texttt{FARM-Base}, top-yielding generators needed 2,936--5,728 executions to surface $\ge 2$ valid keys; in \texttt{FARM-Screen}, hard retirement after 24 non-novel programs stopped comparable generators at 192--416 executions ($10\times$--$20\times$ too early), directly motivating gradual decay without permanent stopping in \tool.}

\begin{table}[t]
  \centering
  \caption{\uthought{Balanced 12-run diagnostic dual-rater study (4 arms $\times$ 3 blocks, 120\,min/run on 6-core slices, blind Claude + Codex agreement).}}
  \label{tab:route1-main}
  \footnotesize\setlength{\tabcolsep}{4pt}
  \begin{tabular}{@{}lrrrrrrrr@{}}
    \toprule
    \textbf{Arm (Workers)} & \textbf{Per-Run} & \textbf{Mean} & \textbf{Union} & \textbf{Valid} & \textbf{1st Grp} & \textbf{Progs} & \textbf{Ctx}$^a$ & \textbf{Cost (\$/Grp)} \\
    \midrule
    \texttt{FARM-Base} (6w) & \texttt{[8,1,3]} & 4.00 & 11 & 31.6\% & 52.6\,m & 101.8K & 34.2K & \$27.08 (\$6.77) \\
    \texttt{FARM-Screen} (6w) & \texttt{[6,5,5]} & \textbf{5.33} & 13 & 35.6\% & \textbf{13.0\,m} & 93.8K & 38.4K & \$33.83 (\textbf{\$6.34}) \\
    \texttt{FARM-Screen} (2w) & \texttt{[4,1,7]} & 4.00 & 11 & 42.9\% & 41.4\,m & 37.2K & 35.2K & \$28.17 (\$7.04) \\
    \texttt{Standalone-30m} (6c) & \texttt{[5,11,3]} & \textbf{6.33} & \textbf{16} & \textbf{54.3\%} & 48.5\,m & 59.4K$^b$ & 92.3K & \$54.19 (\$8.56) \\
    \bottomrule
  \end{tabular}

  \smallskip
  \parbox{\linewidth}{\footnotesize $^a$Median active context (tokens). $^b$In \texttt{Standalone-30m}, all 59.4K oracle executions/run occurred inside agent loops vs.\ 2.9K--3.6K in \texttt{FARM-*}. Hybrid-L3 deduplication across all 59 dual-valid representatives yields nearly identical means (4.00, 5.33, 3.67 vs.\ 4.00 for 2w, and 6.33; 12 unique post-2024 commits).}
\end{table}

\paragraph{Factorial component ablation (99 runs).}
In our 99-run $2^{7-2}$ fractional factorial ablation over seven framework components (\cref{app:eval-rq3}), online bug families brought the first bug 10.6~minutes earlier ($p < 0.001$) and raised distinct bug clusters by $+3.6$ before Holm correction ($p = 0.017$, Holm $p = 0.12$), while bounded experiment sessions cut per-run cost by \$28 (Holm $p = 0.004$) with no measurable loss in bugs.

\finding{Answer to RQ2 (Scheduling, UB Gating, \& Components)}{In our 12-run diagnostic study, geometric screening with \texttt{unsure=0} gating lifted dual-valid groups by $+33.3\%$ and blocked UB reward hacking, while revealing that hard retirement truncates top-yielding generators $10\times$--$20\times$ too early. In 99-run factorial ablations, online bug families accelerated first discovery by 10.6\,min ($p<0.001$) and bounded sessions cut cost by \$28/run (Holm $p=0.004$).}

\subsection{RQ3: Joint Agent and Physical-Core Co-Allocation}\label{sec:eval-rq3}

\begin{figure}[t]
  \centering
  \includegraphics[width=0.98\linewidth]{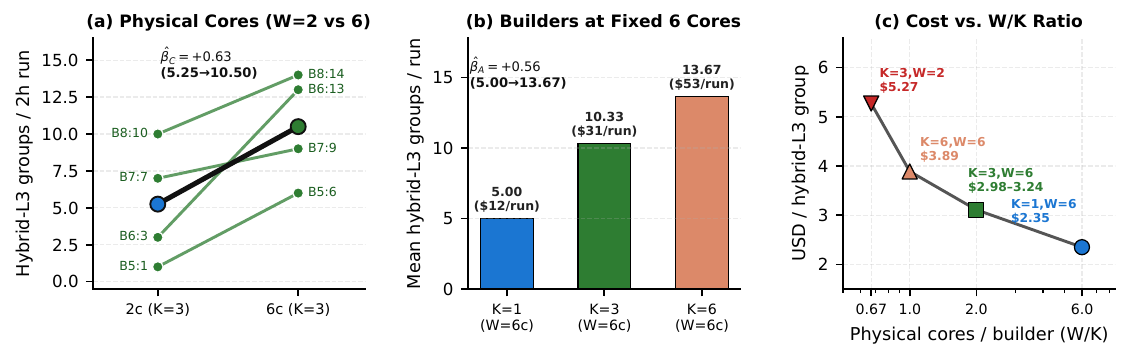}
  \caption{\uthought{Joint agent and physical-core co-allocation on hybrid-L3 groups: \emph{(a)} hard-pinned physical-core scaling ($W=2$ vs.\ $6$ at $K=3$, Blocks~5--8; all 4/4 blocks increase, mean $5.25 \to 10.50$, $\hat{\beta}_C = +0.63$, 95\% CI $[+0.28, +1.42]$); \emph{(b)} builder-count scaling at fixed $W=6$ physical cores ($K \in \{1, 3, 6\}$, Blocks~9--11; mean $5.00 \to 10.33 \to 13.67$, $\hat{\beta}_A = +0.56$); \emph{(c)} unified cost per hybrid-L3 group versus core-to-builder ratio $W/K$, dropping monotonically by $2.2\times$ from \$5.27 ($W/K=0.67$) to \$2.35 ($W/K=6.0$).}}
  \label{fig:cpu-scaling}
\end{figure}

\paragraph{Physical-core scaling vs.\ thread-only concurrency ($W \in \{2, 6\}$ at fixed $K=3$, Blocks~5--8).}
\uthought{Comparing our two controlled CPU-scaling designs on the same hybrid-L3 metric exposes a crucial systems distinction (\cref{fig:cpu-scaling}a).
In Blocks~1--4 and our 12-run diagnostic study ($n=7$ paired blocks), every run shared a 6-core CPU affinity slice while varying only daemon worker threads (2 vs.\ 6 workers); under that thread-only manipulation, 2 workers averaged 7.14 hybrid-L3 groups vs.\ 6.00 for 6 workers ($\hat{\beta}_W = -0.16$, 95\% CI $[-1.24, +0.89]$; pass-based 8.57 vs.\ 6.86, $\hat{\beta}_W = -0.20$), because builders, online triage, and background workers still had all six physical cores available.
When we instead \textbf{hard-pinned the entire process tree} to strictly 2 vs.\ 6 physical cores in Blocks~5--8 (\texttt{FARM} 2c vs.\ 6c, $n=4$ paired blocks), oracle throughput scaled $3.5\times$ (26.1K vs.\ 91.1K runs/2h) and \textbf{six physical cores yielded more hybrid-L3 groups than two cores in all four paired blocks} (\texttt{[6,13,9,14]} vs.\ \texttt{[1,3,7,10]}; mean yield doubled from \textbf{5.25 to 10.50} as core count tripled; cross-run union \textbf{40 vs.\ 17}, $2.35\times$; pass-based \textbf{17.00 vs.\ 6.00}, $2.83\times$).
The estimated physical-core elasticity is positive: \textbf{$\hat{\beta}_C = +0.63$, 95\% paired bootstrap CI $[+0.28, +1.42]$} on hybrid-L3 groups (per-block elasticities $1.63, 1.34, 0.23, 0.31$), which excludes zero while leaving linear scaling ($\beta = 1$) plausible.
Thus, allocating 6 physical cores doubled hybrid-L3 yield and lowered cost/group from \$5.27 to \$3.24, while 2 physical cores still outperformed 6-core \texttt{Standalone} (\$5.27 vs.\ \$18.00/group).}

\paragraph{Builder-count scaling at fixed 6 physical cores ($K \in \{1, 3, 6\}$, Blocks~9--11).}
\uthought{To evaluate the complementary agent axis of $(K, W)$ co-allocation, we ran three additional paired blocks (9 runs $\times$ 120\,min, 2,742 revalidated candidates, 94.7\% blind Claude + Codex agreement across 169 pairs, 55 global hybrid-L3 groups including 11 exact post-2024 commits) holding physical cores fixed at $W=6$ while varying concurrent builders across $K \in \{1, 3, 6\}$ under strict valid-only \tool (\cref{fig:cpu-scaling}b).
As $K$ grew from $1 \to 3 \to 6$, authored generators rose $5.6\times$ (19.7 $\to$ 62.0 $\to$ 110.0/run) and LLM spend scaled nearly linearly from \$11.76 to \$30.80 to \$53.20/run, while total CPU throughput stayed bounded by the 6-core ceiling (107.8K $\to$ 90.8K $\to$ 90.1K oracle runs/2h), reducing CPU screening depth per generator by $6.7\times$ (5,473 $\to$ 1,464 $\to$ 819 runs/generator).
Consequently, mean hybrid-L3 yield grew sublinearly from \textbf{5.00} (\texttt{[0,4,11]}, union 15, 2 exact commits) at $K=1$, to \textbf{10.33} (\texttt{[9,4,18]}, union 25, 6 exact commits; reproducing Blocks~5--8's 10.50) at $K=3$, to \textbf{13.67} (\texttt{[17,21,3]}, union 36, 8 exact commits) at $K=6$ (pass-based means 5.00, 14.67, and 17.67; dual-rater validity 68.2\%, 68.8\%, and 63.9\%).
The corresponding builder-count elasticity is \textbf{$\hat{\beta}_A = +0.56$} across $K=1 \to 6$ ($+0.66$ for $K=1 \to 3$ and $+0.40$ for $K=3 \to 6$; 95\% paired bootstrap CI $[-0.73, +1.46]$ at $n=3$, reflecting heavy-tailed run variance).
Combining Blocks~5--8 and 9--11 onto the single core-to-builder ratio $W/K$ (\cref{fig:cpu-scaling}c) reveals a clean, monotonic cost--throughput frontier: cost per hybrid-L3 group drops $2.2\times$ from \textbf{\$5.27} at $W/K=0.67$ ($K=3, W=2$, CPU-starved) to \textbf{\$3.89} at $W/K=1.0$ ($K=6, W=6$, peak absolute throughput), to \textbf{\$2.98--\$3.24} at $W/K=2.0$ ($K=3, W=6$, balanced knee across both studies), down to \textbf{\$2.35} at $W/K=6.0$ ($K=1, W=6$, $7.7\times$ cheaper than \texttt{Standalone}'s \$18.00).
This mirrors our co-allocation principle (\cref{sec:formulation}): keeping $W/K \ge 2$ avoids CPU starvation so each authored generator receives deep screening, while $K$ trades total LLM budget against wall-clock discovery rate along the Pareto frontier.}

\finding{Answer to RQ3 (Joint Agent \& Physical-Core Co-Allocation)}{Sweeping both physical cores ($W \in \{2, 6\}$ at $K=3$, $\hat{\beta}_C = +0.63$, CI $[+0.28, +1.42]$; masked by thread-only ablations at $\hat{\beta}_W = -0.16$) and builder count ($K \in \{1, 3, 6\}$ at $W=6$, $\hat{\beta}_A = +0.56$, mean $5.00 \to 10.33 \to 13.67$) exposes a clean Pareto frontier governed by $W/K$: raising $W/K$ from $0.67$ to $6.0$ cuts cost per hybrid-L3 group monotonically by $2.2\times$ (\$5.27 $\to$ \$3.89 $\to$ \$2.98--\$3.24 $\to$ \$2.35, $7.7\times$ below \texttt{Standalone}), with $W/K \ge 2$ avoiding CPU starvation.}

\subsection{RQ4: Feedback Coupling vs.\ Context Length}\label{sec:eval-rq4}\label{sec:eval-ablation}

\begin{figure}[t]
  \centering
  \includegraphics[width=0.88\linewidth]{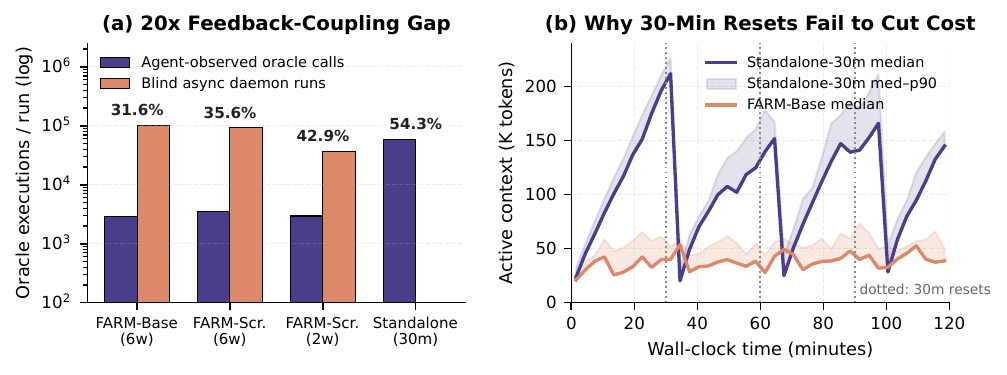}
  \caption{\uthought{Outer-loop feedback coupling and context dynamics. (a)~Agent-observed oracle calls vs.\ blind daemon runs (dual-valid rate above bars). (b)~Active context over time: even with 30-minute resets, \texttt{Standalone-30m} refills to 150K--230K tokens.}}
  \label{fig:coupling-context}
\end{figure}

\uthought{In \cref{tab:route1-main}, forcibly resetting standalone agents every 30 minutes (\texttt{Standalone-30m}, 9 resets/run) refuted two intuitive hypotheses:
(1)~it did \emph{not} halve cost (\$54.19 vs.\ \$60.08 for \texttt{Standalone}), because dense tool loops refilled median context to 92.3K (max 229.6K) while paying cold cache writes on every reset; and
(2)~it preserved 54.3\% dual validity (19/35), indicating that 200K continuous context is unnecessary for high validity.
Trace inspection isolated the real driver (\cref{fig:coupling-context}): \texttt{Standalone-30m} agents directly observed 59,379 oracle runs per run ($20\times$ more than \texttt{FARM-Base} builders' 2,921--3,555), whereas \texttt{FARM-Base} builders received repair tasks in only 8\%--16\% of sessions.}

\finding{Answer to RQ4 (Feedback Coupling vs.\ Context)}{Tight feedback coupling, rather than 200K continuous context, governs outer-loop validity: 30-minute resets kept standalone validity at 54.3\% while still costing \$54.19/run, whereas \texttt{FARM-Base} builders observed $20\times$ fewer oracle calls and received repair tasks in only 8\%--16\% of sessions.}

\subsection{RQ5: Generalizability Beyond GCC}\label{sec:extension}

\uthought{Our title and main controlled study focus on GCC, but the framework itself only assumes a differential-testing setup.}
Only two parts depend on the target.
\uthought{The first part is the scope: within the scope, which inputs are legitimate and which are not.}
\uthought{The second part is an objective that is easy to verify}, that is, the check that tells a bug from a correct result.
We chose these parts for LLVM/Clang, the formally verified C compiler CompCert, three smart-contract compilers (\texttt{solc}, \texttt{solx}, Vyper), and two SMT solvers (Z3, cvc5) (\cref{tab:extension}).
Not every report came from the full framework: most smart-contract reports and the SMT-solver reports came from earlier agent setups without the daemon (\cref{app:extension}).

\begin{table}[t]
  \centering
  \caption{Real-world bug reports across GCC and seven extension targets (checked December 21, 2026), explicitly split by system provenance (\tool with daemon vs.\ earlier agent prototypes without the daemon).}
  \label{tab:extension}
  \footnotesize\setlength{\tabcolsep}{3.8pt}
  \begin{tabular}{@{}lllrrrrr@{}}
    \toprule
    \textbf{Application} & \textbf{Target} & \textbf{Provenance} & \textbf{Rep.} & \textbf{Fix.} & \textbf{Conf.}$^a$ & \textbf{Pend.} & \textbf{D/R}$^a$ \\
    \midrule
    C compilers & GCC & \tool (36) / Earlier (71) & 107 & 36 & 51 & 9 & 11 \\
    & LLVM/Clang & Earlier / standalone & 71 & 15 & 29 & 26 & 1 \\
    & CompCert & Earlier / standalone & 3 & 2 & 0 & 0 & 1 \\
    \midrule
    Smart-contract & \texttt{solc} (Solidity) & Earlier / standalone & 7 & 4 & 1 & 1 & 1 \\
    \quad compilers & \texttt{solx} & \tool (4) / Earlier (8) & 12 & 7 & 1 & 2 & 2 \\
    & Vyper & \tool (3) / Earlier (4) & 7 & 1 & 6 & 0 & 0 \\
    \midrule
    SMT solvers & Z3 & Earlier / standalone & 9 & 1 & 0 & 0 & 8 \\
    & cvc5 & Earlier / standalone & 2 & 2 & 0 & 0 & 0 \\
    \midrule
    \textbf{Total (beyond GCC)} & & \tool (7) / Earlier (104) & \textbf{111} & \textbf{32} & \textbf{37} & \textbf{29} & \textbf{13} \\
    \textbf{Grand Total} & & \tool (43) / Earlier (175) & \textbf{218} & \textbf{68} & \textbf{88} & \textbf{38} & \textbf{24} \\
    \bottomrule
  \end{tabular}

  \smallskip
  \parbox{\linewidth}{\footnotesize $^a$Conf.: confirmed open (total confirmed = Fix.\ + Conf.); Pend.: awaiting response; D/R: duplicate or closed as not planned. On GCC, the 36 full-\tool reports (\texttt{\#129169}--\texttt{\#129743}) achieved 29 confirmed and 12 fixed (2 duplicate); the 71 earlier reports (\texttt{\#128401}--\texttt{\#129140}) achieved 58 confirmed and 24 fixed (9 duplicate). Details in \cref{tab:extension-full}.}
\end{table}

\uthought{Despite the different languages and oracles, the agents uncovered bugs on every target, including two fixed bugs in the formally verified C compiler CompCert\footnote{CompCert's machine-checked proof guarantees semantic preservation for its verified core passes under specific front-end and ABI assumptions; real-world CompCert bugs can still arise in unverified components or boundary assumptions.}.}
Across these seven targets beyond GCC, our agents uncovered bugs leading to 111 human-reviewed reports (69 confirmed, 32 fixed so far), bringing our total to 218 reports (156 confirmed, 68 fixed).
Upstream responses showed why respecting maintainer review capacity matters: Z3 maintainers enforce a policy requiring fuzzer-generated reports to include a fix (closing eight reports accordingly), and an LLVM maintainer rightly asked us to pace submissions rather than filing batches in a single day.
As automated discovery becomes cheaper, disciplined human triage, minimal reduction, and paced disclosure become essential.

\finding{Answer to RQ5 (Generalizability Beyond GCC)}{Across seven targets beyond GCC, our agentic differential-testing paradigm uncovered bugs leading to 111 human-reviewed bug reports (69 confirmed, 32 fixed), including two fixed bugs in CompCert. Full \tool was ported to \texttt{solx} (4 reports) and Vyper (3 reports), while the remaining smart-contract and SMT reports came from earlier agent teams without the daemon.}

\section{Discussion and Limitations}\label{sec:discussion}

\subsection{Durability Under Stronger Future Models}\label{sec:disc-bitter}
\uthought{A natural question for any agentic system is which design choices will survive as foundation models grow stronger and cheaper.
Hand-crafted prompts, static UB checklists, fixed planner--builder roles, and specific scheduling thresholds will likely be absorbed by future models themselves.
By contrast, four physical constraints in agent + CPU discovery are likely to endure:
(1)~CPU execution remains an essential check over sparse, heavy-tailed generator pools, since no purely static model can reliably simulate silent miscompilations across a 15M-line optimizing compiler;
(2)~proxy reward overoptimization~\citep{gao2023scaling} remains a persistent risk whenever search optimizes heavily against loose proxies, making sound validity checks and exact deduplication essential even as models evolve;
(3)~distinct-bug discovery exhibits sublinear returns in CPU runs, so throwing extra cores at a fixed generator pool hits diminishing returns regardless of model intelligence; and
(4)~balancing concise, immediate feedback against bounded LLM context remains a core systems trade-off even as context windows expand.}

\uthought{Consequently, even as prompts and orchestration scripts evolve, four core contributions of this paper will persist under stronger future AI: (i)~our problem framing distinguishing agent + CPU bug discovery from purely agentic benchmarks; (ii)~our strictly offline four-level lazy deduplication hierarchy, which depends on compiler history rather than model heuristics; (iii)~our strict validity gating against UB generator reward hacking, which guards against proxy overoptimization under any capable generator model; and (iv)~splitting routine \texttt{SAME} runs onto dedicated zero-token CPU pools while routing high-signal hit and UB feedback straight back to the builder.}

\subsection{Respecting Maintainer Triage Capacity and Responsible Disclosure}\label{sec:disc-triage}
\uthought{When \tool lowers the cost of discovering a candidate compiler bug to a few dollars at API list prices ($<\$1$ under subscription pricing), open-source maintainers' review and fixing capacity can easily be strained if automated discovery is not paired with strict deduplication and pacing.
Flooding upstream trackers with unreduced or high-volume fuzzer reports harms maintainer productivity and rightly invites rejection.
To be transparent about report quality, we report every closed or duplicate submission alongside our confirmed bugs (\cref{tab:extension}): on GCC, 87 of our 107 reports (81.3\%) are confirmed or fixed, 9 (8.4\%) remain pending triage, and 11 (10.3\%) were closed as duplicates or not planned (dropping to 2 of 36, or 5.6\%, for reports from full \tool with online deduplication); on LLVM/Clang, 1 of 71 (1.4\%) was closed as duplicate/not planned (with 44 confirmed and 26 awaiting triage).
By comparison, classic pre-LLM compiler testing tools in \cref{tab:prior} (CsmithEdge, YARPGen~v2, GrayC, and Kitten) achieved a pooled 95.0\% overall GCC confirmation rate (153/161, with 5.0\% unconfirmed or closed), reflecting the high precision of carefully hand-engineered generators.
Noting that duplicate closures, policy closures, and pending reports are distinct from invalid false positives, our 81.3\% overall GCC confirmation rate and 10.3\% duplicate/closure rate (5.6\% under full \tool) still highlight why strict deduplication is essential before upstream submission.
We believe the right path forward is to couple automated bug discovery with automated program repair, ideally submitting human-reviewed \emph{bug reports together with candidate patches} (issues paired with pull requests) alongside offline deduplication, minimal test-case reduction, and paced disclosure, so that agentic testing respects and supports human maintainers.}

\subsection{Threats to Validity and Limitations}\label{sec:disc-threats}
\paragraph{Construct validity (bug-group granularity, bisection, and UB checking).}
Across all 53 controlled runs (12 diagnostic + 16 Blocks~1--4 + 16 Blocks~5--8 + 9 Blocks~9--11), running exact L3 single-commit bisection across every dual-valid representative resolved all in-bank witnesses to \textbf{47 unique first-failing post-2024 GCC commits} (12 in the diagnostic study, 17 in Blocks~1--4, 24 in Blocks~5--8, and 11 in Blocks~9--11; \cref{sec:eval-rq1,sec:eval-rq3}), eliminating pass-splitting artifacts from fan-out regressions such as \texttt{8b0e43d7ec8}.
We note two standard compiler-testing caveats: first, commit bisection identifies the \emph{first-failing commit}, which can occasionally be a commit that exposed a latent defect in an earlier pass rather than introducing the bug itself; second, while runtime sanitizers plus blind dual-rater review filter out most invalid programs, neither can mathematically guarantee the absence of subtle C undefined behavior (such as pointer-provenance or strict-aliasing corner cases), and pre-bank witnesses still rely on offline release+pass proxies rather than developer-confirmed upstream fixes (\cref{app:identity}, pairwise $F_1 = 0.341$).

\paragraph{Internal and external validity.}
First, our earlier Blocks~1--4 and 12-run diagnostic studies varied background worker concurrency (2 vs.\ 6 workers) on shared 6-core affinity slices; our Blocks~5--8 and 9--11 studies addressed both co-allocation axes by hard-pinning the entire process tree to strictly 2 vs.\ 6 physical cores ($\hat{\beta}_C = +0.63$, 95\% CI $[+0.28, +1.42]$, leaving linear scaling plausible) and sweeping builder count $K \in \{1, 3, 6\}$ on 6 fixed cores ($\hat{\beta}_A = +0.56$, 95\% CI $[-0.73, +1.46]$ at $n=3$; \cref{sec:eval-rq3}).
Second, while pooling all eight end-to-end blocks ($n=8$) establishes a statistically significant L3 yield advantage of \tool over \texttt{Standalone} ($p = 0.0469$), individual 4-block comparisons between close framework variants (\tool vs.\ \texttt{FARM-Base}) still face heavy-tailed run-to-run variance ($p = 0.50$ at $n=4$ despite leading on every metric).
Third, our controlled ablations target GCC with one primary model (Claude Opus~5.5 at medium effort); larger paired sample sizes across additional compilers and models remain valuable future work.

\section{Conclusion}\label{sec:conclusion}

Coding agents can already uncover deep silent wrong-code bugs in mature compilers, yet naive offloading of CPU test execution triggers a sharp throughput paradox: higher candidate volume at lower token cost, but collapsed validity due to UB generator reward hacking and missing builder feedback.
We characterized why optimizing an \emph{agent + CPU} bug-discovery system differs fundamentally from both classic CPU-only fuzzing and purely agentic benchmarks, and built \tool to pair short-context agentic reasoning with a zero-token CPU worker pool via Soft-Doubling Thompson Sampling with strict validity gating, event-triggered instant callbacks, and four-level lazy online deduplication.

Across 53 controlled dual-rater GCC runs, decoupled short-context execution (\tool and \texttt{FARM-Base}, $\sim$35K median context) consistently cuts per-run LLM cost by 42\%--49\% relative to standalone Claude Code.
Under hybrid L3 deduplication across all eight paired 6-core blocks ($n=8$), 6-core \tool discovers $2.27\times$ more distinct valid bug groups than \texttt{Standalone} (8.50 vs.\ 3.75/run, two-sided paired sign-flip $p=0.047$).
In our 16-run strict valid-only, hard-pinned physical-core study, 6-core \tool leads every arm in mean hybrid-L3 groups (10.50 vs.\ 8.00 for \texttt{FARM-Base} and 3.50 for \texttt{Standalone}), cross-run union (40 vs.\ 26 and 12; 13 vs.\ 6 and 5 exact post-2024 commits), dual-rater validity (68.0\%), and cost per group (\$3.24 vs.\ \$3.99 and \$18.00; $5.56\times$ cheaper than \texttt{Standalone}, $4.34\times$--$8.22\times$ across every leave-one-block-out check).
Sweeping both physical cores ($W \in \{2, 6\}$, $\hat{\beta}_C = +0.63$, 95\% CI $[+0.28, +1.42]$) and builder count ($K \in \{1, 3, 6\}$ on 6 fixed cores, $\hat{\beta}_A = +0.56$) reveals a monotonic $2.2\times$ drop in cost per hybrid-L3 group as $W/K$ increases from 0.67 (\$5.27) to 6.0 (\$2.35, $7.7\times$ cheaper than \texttt{Standalone}).
Across our broader research project (43 reports directly from full \tool, 175 from earlier agent prototypes), our agents uncovered bugs that we reviewed and submitted as 218 bug reports (156 confirmed, 68 fixed) across GCC, LLVM/Clang, the formally verified C compiler CompCert, Solidity compilers, and SMT solvers, demonstrating both the practical potential of decoupled agentic testing and the measurement rigor needed to evaluate it reliably.

\section*{AI Use Disclosure}
LLM agents are the subject of this work: Claude Opus~5.5, run in Claude Code, wrote the program generators and searched for the bugs in the GCC experiments.
Two LLM raters judged whether the candidate programs are free of undefined behavior (\cref{sec:motivation-setup}).
We also use LLM-based assistants to help write the code of the framework and the analysis scripts, and to draft and edit the text of this paper.
The authors take full responsibility for the content.

\section*{Data Availability}
All framework code, prompts, anonymized candidate programs, dual-rater review logs, offline scheduler traces (728 generators), exact commit-bisection outputs, and plotting scripts will be released in a public archival artifact upon acceptance.

\bibliographystyle{ACM-Reference-Format}
\bibliography{references}

\ifwithappendix
\newpage
\appendix
\raggedbottom

\clearpage
\section*{\Large Appendix}
\newcommand{\appline}[2]{\noindent\hyperref[#1]{\ref*{#1}\quad #2}\dotfill\pageref{#1}\par}
\appline{app:legacy-farm}{Five-Minute-Caching Motivating Study, Bug Breakdown, and Factorial Ablation}
\appline{app:ub-hacking}{Undefined-Behavior Generator Reward Hacking}
\appline{app:four-level}{Four-Level Lazy Bug-Identification Hierarchy and BugLens Comparison}
\appline{app:reports}{Prior Reports and Priority}
\appline{app:motivation}{Motivating Study and Implementation Notes}
\appline{app:cost-accounting}{Budget Accounting and Targets Beyond GCC}

\section{Five-Minute-Caching Motivating Study, Bug Breakdown, and Factorial Ablation}\label{app:legacy-farm}

\uthought{As part of our motivating study under five-minute prompt caching (November~30, 2026 GCC trunk snapshot), we evaluated the initial decoupled prototype using 16-commit culprit ranges before moving to one-hour prompt caching, root-cause attribution, and our strong standalone baseline (\texttt{Standalone}) in \cref{sec:evaluation}. We preserve these results here for completeness.}

\paragraph{Motivating-Study Baseline Comparison (Five-Minute Cache).}
On the November~30 snapshot (Claude Opus~5.5, medium effort, two hours on six dedicated cores), we ran ten runs of the decoupled framework, four runs of an uncoordinated Claude Code baseline (three agents on two cores each sharing a message channel, without pre-packaged prompts or online deduplication), and 99 runs of a $2^{7-2}$ fractional factorial ablation (\cref{app:eval-rq3}).
\Cref{tab:legacy-rq2} summarizes the comparison: the framework found a median of 6 culprit ranges vs.\ 1.5 ($p = 0.059$, Mann--Whitney $U$ test; median difference 4.5, 95\% CI $[-2, 8]$) and reached its first bug in 13.1 vs.\ 69.3~minutes at \$3.53 vs.\ \$5.02 per bug.
Under five-minute caching, the uncoordinated baseline wrote 1.83M cache tokens per run (82\% after $>5$-minute shell waits, 91.7\% wall time in shell commands), whereas the framework cut cache writes to 1.27M (5.8\% after $>5$-minute gaps) and kept six workers busy 78.5\% of the run, though 60\% of worker time went to zero-bug generators.
Switching to one-hour caching in \cref{sec:evaluation} eliminated waiting-induced cache expiry ($\sim 1\%$ post-5-minute writes in both arms) and exposed the deeper UB reward-hacking and feedback-coupling failures of \cref{sec:formulation}.

\begin{table}[htb]
  \centering
  \caption{Motivating-study comparison on the November~30 GCC snapshot under five-minute prompt caching (two hours, six cores, 16-commit culprit-range metric). With four baseline runs, the difference in bugs per run is not significant ($p = 0.059$). First bug: median minutes; runs without a bug count as 120.}
  \label{tab:legacy-rq2}
  \footnotesize\setlength{\tabcolsep}{4pt}
  \begin{tabular}{@{}lrrrr@{}}
    \toprule
    & \multicolumn{2}{c}{Full runs} & \multicolumn{2}{c@{}}{First \$12.76} \\
    \cmidrule(lr){2-3}\cmidrule(l){4-5}
    Metric & Alone & Framew. & Alone & Framew. \\
    \midrule
    Runs (runs with a bug) & 4 (3) & 10 (10) & 4 (3) & 10 (10) \\
    Bugs per run, median (mean) & 1.5 (2.75) & 6.0 (6.60) & 1.5 (2.00) & 4.0 (3.60) \\
    Bugs over all runs (new) & 11 (6) & 35 (18) & 8 (4) & 17 (8) \\
    First bug (median min) & 69.3 & 13.1 & 69.3 & 13.1 \\
    Cost per run (\$) & 13.82 & 23.31 & $\leq$12.76 & 12.76 \\
    \$ per bug (counted per run) & 5.02 & 3.53 & -- & -- \\
    \bottomrule
  \end{tabular}
\end{table}

\paragraph{Bug Distribution Across GCC Subsystems.}
Across all 113 runs on the November~30 snapshot, agents found 114 distinct culprit ranges (87 new; one of the 114 ranges was subsequently flagged invalid during internal review, leaving 113 valid ranges).
\Cref{tab:kinds} groups the 114 logged ranges by optimization area and first failing release: the vectorizer led with 24 bugs, no single subsystem exceeded 21\%, and 98 of 114 were recent (trunk or GCC~16).

\begin{table}[htb]
  \centering
  \caption{The 114 distinct culprit ranges from the November~30 snapshot campaign by optimization area (left) and first failing release (right).}
  \label{tab:kinds}
  \footnotesize\setlength{\tabcolsep}{4pt}
  \begin{tabular}[t]{@{}lr@{}}
    \toprule
    Area & Bugs \\
    \midrule
    Vectorizer & 24 \\
    Loops, SCEV & 16 \\
    Value ranges (VRP) & 15 \\
    Scalar (PRE, VN, DSE, SRA) & 13 \\
    Widening mul, bswap & 12 \\
    IPA & 8 \\
    \texttt{match.pd}, folding & 7 \\
    Jump threading, CFG & 5 \\
    x86 back end & 4 \\
    Other (PHI-opt, CRC, RTL) & 10 \\
    \bottomrule
  \end{tabular}\hspace{2.5em}
  \begin{tabular}[t]{@{}lr@{}}
    \toprule
    First release & Bugs \\
    \midrule
    Trunk only & 53 \\
    GCC~16 & 45 \\
    GCC~15 & 9 \\
    GCC~14 & 5 \\
    GCC~13 & 1 \\
    GCC~12 & 1 \\
    \bottomrule
  \end{tabular}
\end{table}

\subsection{Fractional Factorial Ablation (99 Runs)}\label{app:eval-rq3}
We ran a $2^{7-2}$ resolution-IV fractional factorial design (32 configurations $\times$ 3 blocks plus 3 all-earlier runs = 99 runs) over seven framework components: experiment sessions (S) vs.\ one generator per session, online bug families (F) vs.\ pass keys only, area-level planner (P) vs.\ recipe planner, optimization-report tool (C), GCC test suite (T), wait/dashboard tools (W), and daemon watchdog (G).
\Cref{tab:ablation-arms} summarizes the core component predictions.
Online bug families brought the first bug 10.6~minutes earlier ($p < 0.001$) and raised distinct bug clusters by $+3.6$ on a mean of 17.0 ($p = 0.017$, Holm $p = 0.12$).
Experiment sessions showed no measurable loss in bugs while cutting cost by \$27.6 per run ($p < 0.001$, Holm $p = 0.004$) and raising bugs per \$10 by $+3.9$ (Holm $p = 0.004$) by reducing builder sessions from 65 to 23 per run.
The remaining components (C, T, W, P, G) shifted context by 2K--3K tokens without affecting bug yield or cost.

\begin{table}[htb]
  \centering
  \caption{Core component ablation predictions linked to Stage~1 findings.}
  \label{tab:ablation-arms}
  \footnotesize\setlength{\tabcolsep}{3.5pt}
  \begin{tabular}{@{}l>{\raggedright\arraybackslash}p{4.6cm}>{\raggedright\arraybackslash}p{4.8cm}@{}}
    \toprule
    Finding & Removed component & Predicted effect \\
    \midrule
    1 (\cref{sec:finding1}) & Csmith and YARPGen re-enabled & More time on saturated fuzzers; fewer bugs \\
    2 (\cref{sec:finding2}) & Time budget stated in prompt & Premature stopping; fewer late-run bugs \\
    3 (\cref{sec:finding3}) & Snapshot bug families disabled (factor F) & Fewer distinct bugs; slower first bug \\
    4 (\cref{sec:finding4}) & Agents run foreground fuzz loops & Idle cores while thinking; higher \$/bug \\
    \bottomrule
  \end{tabular}
\end{table}

\section{Undefined-Behavior Generator Reward Hacking}\label{app:ub-hacking}

\uthought{A recurring failure mode in closed-loop compiler-testing frameworks is \emph{undefined-behavior (UB) generator reward hacking}: an adaptive CPU scheduler intended to prioritize productive generators instead concentrates compute on generators that emit sanitizer-escaping UB (strict-aliasing violations, struct-padding reads, vector signed overflow, unsequenced side effects, or misused \texttt{pure} attributes).
Because compilers exploit UB at \texttt{-O3} while preserving naive evaluation at \texttt{-O0}, such programs pass differential screening as candidate witnesses at a much higher rate than genuine miscompilations ($\lambda_{\mathrm{UB}} \gg \lambda_{\mathrm{valid}}$).
Echoing reward-model overoptimization under sustained optimization pressure~\citep{gao2023scaling}, optimizing CPU allocation against a leaky proxy reward degrades true validity regardless of base model capability.}

\uthought{\paragraph{Formal Divergence Mechanism.}
Consider a stationary Gamma--Poisson Thompson Sampling scheduler comparing a UB-emitting arm $a_{\mathrm{UB}}$ ($\lambda_{\mathrm{valid}} = 0$) against a genuine bug-finding arm $a_{\mathrm{good}}$.
Because distinct real bugs inside a single generator are finite and sampled without replacement, $a_{\mathrm{good}}$'s marginal new-family rate decays with execution count ($\lambda_{\mathrm{valid}}(n) \to 0$).
If $a_{\mathrm{UB}}$ triggers proxy-rewarded events (such as new pass keys or \texttt{unsure} reviews) at a sustained rate $\lambda_{\mathrm{UB}} > 0$ with proxy weight $w_{\mathrm{UB}} > 0$, then once $\lambda_{\mathrm{valid}}(n) < w_{\mathrm{UB}}\lambda_{\mathrm{UB}}$, the posterior probability that $a_{\mathrm{UB}}$ out-draws $a_{\mathrm{good}}$ approaches $1$, diverting $\Omega(1)$ CPU share to zero-validity arms.}

\uthought{\paragraph{Empirical Evidence and Mitigations.}
We observed three mechanisms:
(1)~rewarding every new pass key let one UB generator produce 11/11 invalid candidates in a 20-minute trial;
(2)~giving \texttt{unsure} verdicts a permanent $0.5$ reward let \texttt{unsure} keys claim 32\% of new keys (21/65) across five two-hour runs, driving a $3.6\times$ candidate surge (699 vs.\ 194) while validity fell to 22\% vs.\ 68\%; and
(3)~without immediate builder repair, UB-prone generators kept accumulating candidates between 30-minute planner cycles.
Our mitigations harden the external reward anchor: (i)~strictly zero credit ($w_{\mathrm{unsure}} = 0$) for unverified or \texttt{unsure} keys; (ii)~marking any generator with $\ge 2$ invalid keys and $0$ valid keys as \emph{suspect}; and (iii)~routing invalid-verdict diagnostics back to the owning builder immediately.}

\section{Four-Level Lazy Bug-Identification Hierarchy and BugLens Comparison}\label{app:four-level}\label{app:identity}

\uthought{Online bug identification inside a live testing campaign faces a steep cost--resolution trade-off: coarse signals (earliest failing release) cost one compilation but merge unrelated bugs, whereas fine signals (exact commit bisection and optimization-pass localization) separate bugs accurately but are too expensive to run eagerly on every candidate.
Inspired by multi-level caches and lazy radix tries, we organize four strictly offline signals from coarsest to finest and refine a witness \emph{only when it collides with a prior resident at the current level} (\cref{fig:four-level-lazy,tab:four-level-arch}).}

\begin{figure}[htb]
  \centering
  \includegraphics[width=0.90\linewidth]{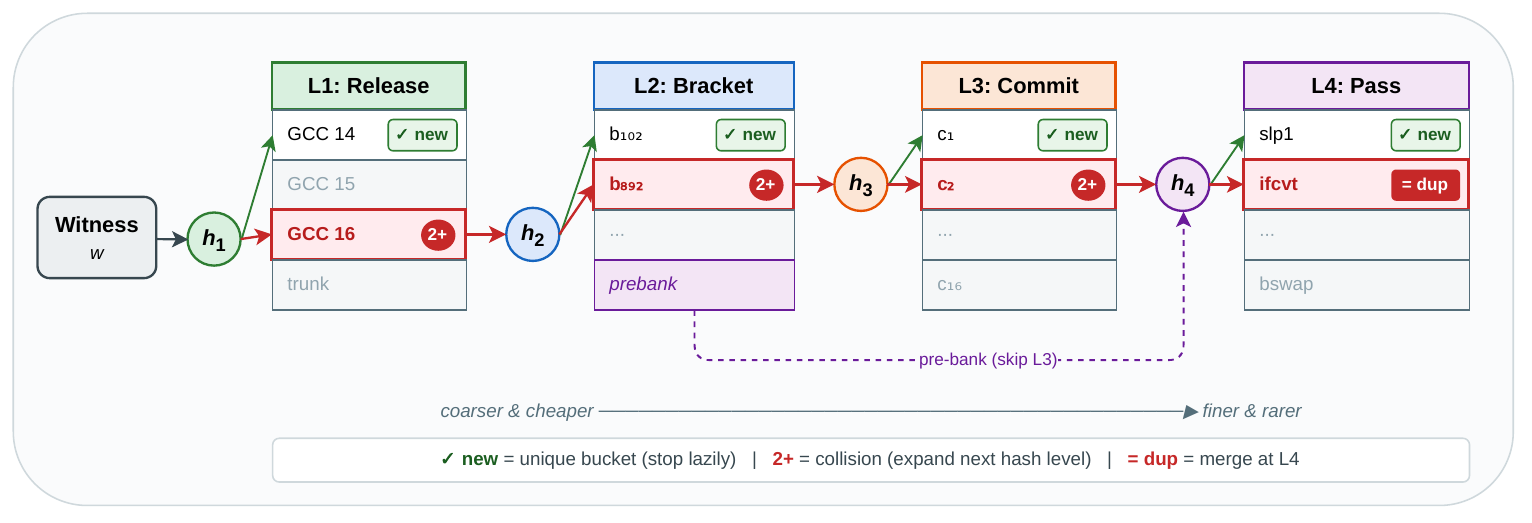}
  \caption{\uthought{Hash-bucketing view of the four-level lazy online bug-identity hierarchy. Each witness $w$ hashes into coarse release buckets ($h_1$) and stops immediately if unique (\textbf{\checkmark~new}); colliding buckets (\textbf{2+}) lazily expand into finer levels ($h_2$--$h_4$), merging duplicates only at L4.}}
  \label{fig:four-level-lazy}
\end{figure}

\begin{table}[htb]
  \centering
  \caption{\uthought{Summary of the four-level lazy bug-identification hierarchy (strictly offline; triggered only on collision).}}
  \label{tab:four-level-arch}
  \footnotesize\setlength{\tabcolsep}{3.5pt}
  \begin{tabular}{@{}llll@{}}
    \toprule
    \textbf{Level} & \textbf{Signal} & \textbf{Trigger} & \textbf{Per-Witness Cost} \\
    \midrule
    L1 & Earliest failing release$^a$ & Every witness & 1--8 compiles (1 for trunk) \\
    L2 & 16-commit snapshot bracket$^b$ & Same L1 release & $\approx 10$ compiles, 0 builds \\
    L3 & Exact culprit commit ($16{\to}1$) & Same in-bank bracket & $\le 4$ cached builds \\
    L4 & Last specific disabling pass & Same commit / pre-bank & Reverse scan + pass cache \\
    \bottomrule
  \end{tabular}

  \smallskip
  \parbox{\linewidth}{\footnotesize $^a$Preinstalled historical GCC releases (\texttt{7.5}--\texttt{16.2}, \texttt{trunk}). $^b$Returns bracket $b_i$ or pre-bank (skips L3 to L4).}
\end{table}

\subsection{Equivalence, Sandbox Isolation, and Online Replay Speedup}
\uthought{Without the optional L4 pass cache, the lazy hierarchy satisfies \emph{exact partition equivalence} with eager four-level identification: any two witnesses separated at L1, L2, or L3 would receive distinct four-level tuples eagerly.
On a collision split, the daemon atomically renames the prior resident's key under a re-entrant lock, preserving its validity verdict and bandit reward.
Untrusted agent programs never touch the compiler git mirror: L3 build requests pass over a lightweight host channel that verifies every hash is a strict ancestor of the frozen target commit and caches built binaries into a read-only mount.}

\uthought{\Cref{tab:four-level-eval} replays all 109 representative witnesses from five two-hour GCC~17 runs on isolated six-core slices.
Relative to eager legacy online identification, our four-level lazy hierarchy cuts total compilations by 65\% (44,757 to 15,777) and wall-clock time by $1.94\times$ (up to $4.56\times$), while avoiding pure commit bisection's collapse of all 76 pre-bank witnesses into one bucket per run.}

\begin{table}[htb]
  \centering
  \caption{\uthought{Head-to-head offline replay on five GCC~17 runs (109 real witnesses, six-core slices). \emph{Four-Level Lazy} cuts compilations by 65\% and wall-clock time by $1.94\times$ (up to $4.56\times$) vs.\ \emph{Eager Legacy} while separating both in-bracket commits and pre-bank legacy bugs.}}
  \label{tab:four-level-eval}
  \footnotesize\setlength{\tabcolsep}{2.4pt}
  \begin{tabular}{@{}l|rrr|rrr|rrl@{}}
    \toprule
    & \multicolumn{3}{c|}{Pure Commit} & \multicolumn{3}{c|}{Eager Legacy} & \multicolumn{3}{c}{Four-Level Lazy (Ours)} \\
    Run ($n$) & Time & Comp. & Bugs & Time & Comp. & Bugs & Time & Comp. & Bugs (depths) \\
    \midrule
    Run~1 (21) & 68.1\,s & 152 & 3 & 703.4\,s & 8,657 & 12 & 1,071.1\,s$^{\dagger}$ & 4,944 & 16 (L1:2, L3:1, L4:13) \\
    Run~2 (20) & 29.7\,s & 40 & 1 & 1,189.8\,s & 8,156 & 10 & 671.2\,s & 4,211 & 8 (L1:1, L4:7) \\
    Run~3 (20) & 325.4\,s & 106 & 3 & 981.6\,s & 8,208 & 9 & 432.1\,s & 2,229 & 9 (L1:1, L2:2, L4:6) \\
    Run~4 (22) & 169.2\,s & 226 & 4 & 1,308.5\,s & 9,103 & 8 & 398.9\,s & 2,154 & 10 (L1:3, L4:7) \\
    Run~5 (26) & 162.5\,s & 78 & 3 & 1,415.1\,s & 10,633 & 17 & 310.1\,s & 2,239 & 12 (L1:3, L4:9) \\
    \midrule
    \textbf{Total (109)} & \textbf{754.9\,s} & \textbf{602} & \textbf{14} & \textbf{5,598.3\,s} & \textbf{44,757} & \textbf{56} & \textbf{2,883.4\,s} & \textbf{15,777} & \textbf{55} \\
    \bottomrule
  \end{tabular}

  \smallskip
  \parbox{\linewidth}{\footnotesize $^{\dagger}$Includes 6 cold L3 incremental compiler builds cached permanently for subsequent runs.}
\end{table}

\subsection{Empirical Comparison with BugLens and Clustering Criteria}\label{app:identity-compare}
\uthought{We directly tested BugLens's~\citep{zhou2026buglens} exact furthest-point-first ranker across 100 trials on three GCC~17 ground-truth datasets (\cref{tab:buglens-ranking}): (a)~1,546 valid witnesses (49 bugs), (b)~the 954-witness fixing-commit-only subset (23 bugs), and (c)~a single multi-bug 16-commit bracket mixing 15 distinct bugs across 79 witnesses.
Globally, BugLens's full-pass Hamming distance degrades near random order on the tail (793.2 vs.\ 846.3 programs to find all 23 fixing-commit bugs, vs.\ 282.7 for culprit round-robin), and real delta debugging over 155 GCC \texttt{-O3} flags takes 8.4--71.9\,s (median 32\,s) per witness.
Inside the multi-bug bracket, however, pass information is essential (18.1 vs.\ 52.3 programs for 10/15 bugs).
\Cref{tab:identity-compare} shows that pairing the snapshot bracket with only the \emph{last specific disabling pass} (excluding upstream enabling passes such as \texttt{ipa-cp}, which caused IR-diff localization to collapse 11/12 distinct bugs onto \texttt{100t.fixup\_cfg3}) preserves BugLens-level purity (0.913 vs.\ 0.934) while cutting group over-splitting by 65\% (454 to 161) and tripling pairwise F1 (0.112 to 0.341).}

\begin{table}[htb]
  \centering
  \caption{\uthought{Mean programs inspected to find $K$ distinct ground-truth bugs across 100 trials (lower is better) on our GCC~17 datasets.}}
  \label{tab:buglens-ranking}
  \footnotesize\setlength{\tabcolsep}{2.8pt}
  \begin{tabular}{@{}l|rrr|rr|rrr@{}}
    \toprule
    & \multicolumn{3}{c|}{All 1,546 (49 bugs)} & \multicolumn{2}{c|}{Fix 954 (23 bugs)} & \multicolumn{3}{c}{Bracket 79 (15 bugs)} \\
    Method & $K{=}20$ & $K{=}45$ & $K{=}49$ & $K{=}20$ & $K{=}23$ & $K{=}5$ & $K{=}10$ & $@50$ \\
    \midrule
    BugLens (Full: Bisect + Opt) & 36.8 & 594.4 & 1442.1 & 67.7 & 793.2 & \textbf{7.4} & \textbf{18.1} & \textbf{14/15} \\
    BugLens (Bisect only) & \textbf{36.5} & 965.7 & 1365.1 & 61.7 & 687.2 & 12.9 & 52.3 & 9/15 \\
    Culprit round-robin & 37.0 & 419.7 & 1249.3 & 61.8 & \textbf{282.7} & 9.9 & 30.1 & 12/15 \\
    Culprit + pass-key RR & 36.9 & \textbf{402.5} & \textbf{1104.6} & \textbf{60.9} & 308.4 & 8.6 & 26.6 & 13/15 \\
    Random (no dedup) & 77.5 & 1078.4 & 1454.3 & 528.7 & 846.3 & 9.2 & 29.9 & 12/15 \\
    \bottomrule
  \end{tabular}
\end{table}

\begin{table}[htb]
  \centering
  \caption{\uthought{Offline clustering criteria on 1,546 GCC~17 witnesses (49 bugs) and the 954 fixing-commit subset (23 bugs). Pairing the snapshot bracket with the last specific pass preserves purity while cutting group inflation by 65\% and tripling pairwise F1.}}
  \label{tab:identity-compare}
  \footnotesize\setlength{\tabcolsep}{3.0pt}
  \begin{tabular}{@{}lrrrrrr@{}}
    \toprule
    Offline criterion & Grp (All) & Grp (Fix) & Purity & Pair Prec. & Split/Bug & Pair F1 \\
    \midrule
    Commit bracket only & 113 & 70 & 0.804 & 0.712 & 4.74$\times$ & 0.583 \\
    Last specific pass only & 82 & 60 & 0.821 & 0.820 & 5.00$\times$ & 0.555 \\
    \textbf{Bracket + Last pass (ours)} & \textbf{294} & \textbf{161} & \textbf{0.913} & \textbf{0.917} & \textbf{8.48$\times$} & \textbf{0.341} \\
    Bracket + Full pass (BugLens) & 729 & 454 & 0.934 & 0.891 & 21.13$\times$ & 0.112 \\
    \bottomrule
  \end{tabular}
\end{table}

\subsection{Scope and Limits of Bisection}\label{app:scope}
\uthought{We focus on silent wrong-code miscompilations where \texttt{-O0} and \texttt{-O3} exit normally with different outputs~\citep{wang2013optsafe,li2023compdiff}, which matter in practice about as much as user-reported bugs~\citep{marcozzi2019matter}.
As noted by BugLens~\citep{zhou2026buglens}, commit bisection identifies the exposing commit rather than always the original latent commit, cannot split pre-history bugs without Level~4 pass localization, and assumes monotonic failure after introduction.}

\section{Prior Reports and Priority}\label{app:reports}
To compare public bug lists uniformly (\cref{tab:prior}), we read the live tracker status of every report: a report is \emph{confirmed} when GCC marks it NEW, ASSIGNED, REOPENED, SUSPENDED, or fixed, or LLVM marks it \texttt{confirmed} or completed.
\label{sec:bg-priority}\Cref{tab:priority} compares GCC developer priority (P1/P2 vs.\ default P3~\citep{gccbugmanagement}): 58\% of our confirmed reports are P1/P2 vs.\ 19\% of other GCC reports in the same five weeks ($p < 10^{-11}$, Fisher's exact test), and 70\% vs.\ 50\% among wrong-code regressions ($p = 0.012$).

\begin{table}[htb]
  \centering
  \caption{Share of confirmed GCC reports marked P1 or P2 (priority-audited snapshot, December~9, 2026). $p$: Fisher's exact test against this work.}
  \label{tab:priority}
  \footnotesize\setlength{\tabcolsep}{3.5pt}
  \begin{tabular}{@{}lrrrr@{}}
    \toprule
    Reports & This work & Others (5 wk) & Others (1 yr) & Prior works \\
    \midrule
    All & 43/74 (58\%) & 115/605 (19\%), $p{<}10^{-11}$ & 673/3695 (18\%), $p{<}10^{-13}$ & 105/215 (49\%) \\
    Regressions & 40/57 (70\%) & 110/271 (41\%), $p{<}10^{-4}$ & 595/1371 (43\%), $p{<}10^{-3}$ & 96/137 (70\%) \\
    Wrong-code regr. & 40/57 (70\%) & 74/149 (50\%), $p{=}0.012$ & 283/472 (60\%), $p{=}0.15$ & 34/42 (81\%) \\
    \bottomrule
  \end{tabular}
\end{table}

\section{Motivating Study and Implementation Notes}\label{app:motivation}\label{app:framework}

\paragraph{Stage~1 Tool Breakdown.}
In Stage~1 (42 runs, 140 headless Claude Code sessions, no network, 2 cores/agent), the check command required normal exit with differing \texttt{-O0}/\texttt{-O3} output, zero UBSan/ASan reports, and invariant \texttt{-O0} output under \texttt{-ftrivial-auto-var-init=pattern} and \texttt{=zero}.
\Cref{fig:f0} breaks down shell time, shell calls, and LLM tokens: Csmith and YARPGen consumed 10.4\% of shell time across 137/140 sessions (55 submissions, 0 candidates, $<5.5\%$ rate at 95\% confidence~\citep{hanley1983zero}), whereas agent-authored scripts produced 1,918 submissions, 870 candidates, and all 371 valid programs.

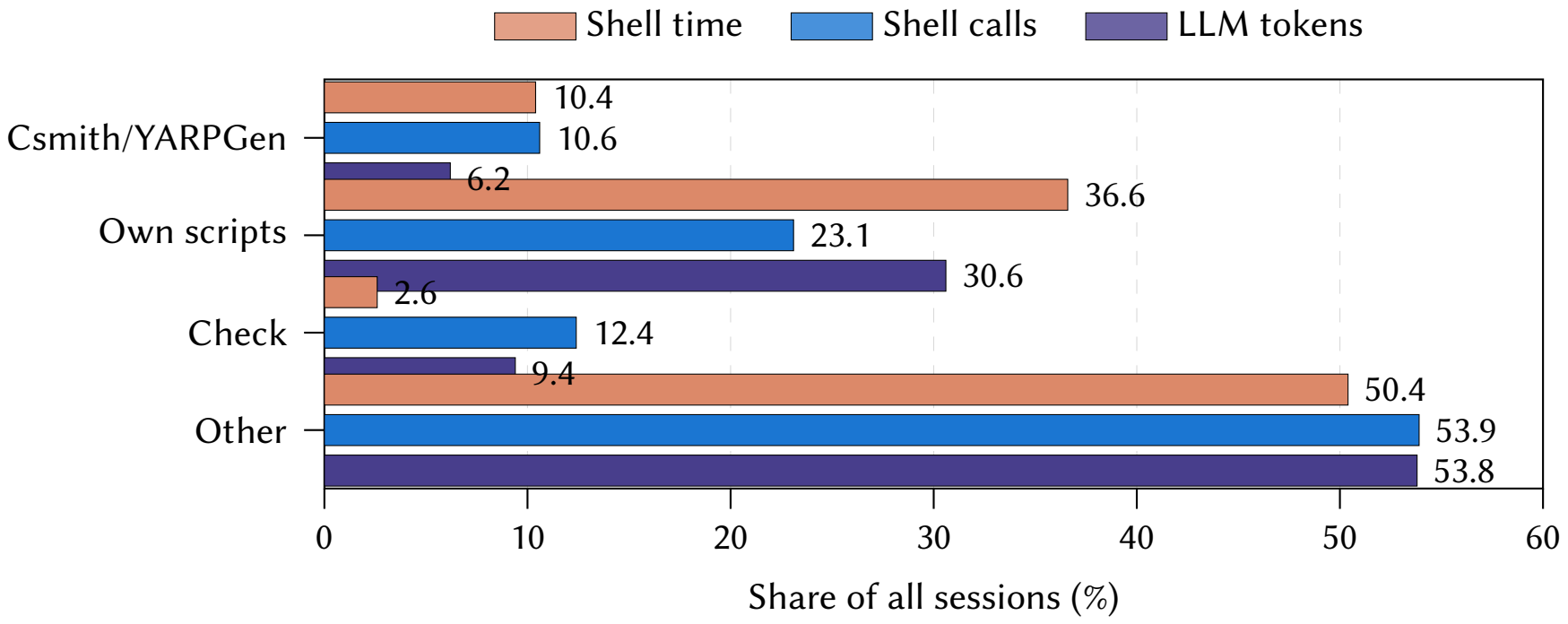
\begin{figure}[htb]
  \centering
  \begin{tikzpicture}
    \begin{axis}[paperplot, xbar, width=0.76\linewidth, height=4.6cm, bar width=6.5pt, ymajorgrids=false, xmajorgrids,
      xlabel={Share of all sessions (\%)}, xmin=0, xmax=60,
      symbolic y coords={Csmith/YARPGen,Own scripts,Check,Other}, ytick=data, y dir=reverse,
      reverse legend, area legend,
      legend style={at={(0.5,1.04)}, anchor=south, legend columns=-1, /tikz/every even column/.append style={column sep=8pt}},
      nodes near coords, enlarge y limits=0.2]
      \addplot[fill=plotviolet, draw=black, very thin] table[x=tokens, y=cat] {data/f0_tools.dat};
      \addplot[fill=plotblue, draw=black, very thin] table[x=calls, y=cat] {data/f0_tools.dat};
      \addplot[fill=plotorange, draw=black, very thin] table[x=time, y=cat] {data/f0_tools.dat};
      \legend{LLM tokens, Shell calls, Shell time}
    \end{axis}
  \end{tikzpicture}
  \caption{Stage~1 breakdown of shell time, shell calls, and LLM tokens across 140 sessions: Csmith/YARPGen consume 10.4\% of shell time yet yield 0 of 371 valid programs.}
  \label{fig:f0}
\end{figure}

\paragraph{Experiment Sessions and Cache Break-Even.}\label{app:fw-session}\label{app:cache}
Capping each builder session to one idea and up to three short experiments (passing only a $\le 2$K-token handoff note with \texttt{NEXT: continue/stop}, akin to Reflexion~\citep{shinn2023reflexion}) reduced builder sessions from 65 to 23 per run and model calls from 996 to 599, saving \$27.6/run at identical 36K median context.
Under five-minute caching ($\theta=5$), keep-alive calls pay $0.05\,p\,x$ per $\theta'$ min vs.\ $1.2\,p\,x$ for a cache rewrite (breaking even only for waits $<24\,\theta'$), while one-hour caching raises write price from $1.25\,p$ to $2\,p$ but eliminates waiting-induced rewrites ($\sim 1\%$ post-5-min writes in \cref{sec:evaluation}).

\paragraph{Negative Design Trials.}\label{sec:fw-negative}
We dropped four designs that underperformed:
(1)~one-hour cache / keep-alive under 5-min baselines did not cut cost per agent-hour (\$2.07 default vs.\ \$2.18 one-hour vs.\ \$2.40 keep-alive, as keep-alive made 53\% more calls);
(2)~letting agents reduce and report bugs pulled them off search (\cref{sec:finding2});
(3)~rewarding every new pass key triggered UB reward hacking (11/11 invalid candidates in 20\,min); and
(4)~prescriptive planner recipes underperformed area-and-reason guidance.
We kept optimization-report and GCC-test tools since they had zero measurable cost.

\section{Budget Accounting and Targets Beyond GCC}\label{app:cost-accounting}\label{app:extension}

\uthought{All main-text tables report \emph{reproducible API list-price equivalent}~\citep{anthropicpricing} computed from logged token counts.
Under a flat-rate Anthropic Max subscription (\$100--\$200/month), effective out-of-pocket spend is roughly $5\times$--$10\times$ lower ($\approx\$3$--\$6 per two-hour \tool run, $<\$1$ per valid bug; \cref{tab:cost-accounting}), while 6 dedicated CPU cores cost $<\$0.50$ per run.}

\begin{table}[htb]
  \centering
  \caption{\uthought{Budget breakdown: reproducible API list-price equivalent vs.\ estimated out-of-pocket spend under a \$200/month Anthropic Max subscription ($\approx 8\times$--$10\times$ effective discount).}}
  \label{tab:cost-accounting}
  \footnotesize\setlength{\tabcolsep}{3.8pt}
  \begin{tabular}{@{}lrrr@{}}
    \toprule
    \textbf{Scope} & \textbf{API List-Price Equiv.} & \textbf{Est.\ Subscr.\ USD} & \textbf{CPU (6c)} \\
    \midrule
    Single 2h \tool (6c / 2c) & \$34.02 / \$27.67 (\$3.24 / \$5.27 per L3) & $\approx\$3$--\$6 ($<\$1$/bug) & $<\$0.50$ \\
    Single 2h \texttt{Standalone} (6c) & \$52.64--\$63.01 (\$13.16--\$18.00 per L3) & $\approx\$6$--\$11 ($\approx\$2$/bug) & $<\$0.50$ \\
    Diagnostic study (12 runs) & $\approx\$430$ & $\approx\$45$--\$85 & $<\$6$ \\
    Blocks~1--4 (worker study, 16 runs) & $\approx\$570$ & $\approx\$60$--\$115 & $<\$8$ \\
    Blocks~5--8 (physical-core, 16 runs) & \$626.60 & $\approx\$60$--\$125 & $<\$8$ \\
    Blocks~9--11 (builder sweep, 9 runs) & \$287.28 & $\approx\$30$--\$60 & $<\$5$ \\
    \bottomrule
  \end{tabular}
\end{table}

\begin{table}[htb]
  \centering
  \caption{\uthought{Per-run breakdown of the primary hard-pinned physical-core study (Blocks~5--8, 16 runs, 120\,min/run, 91.5\% blind Claude + Codex agreement, \$8/MTok 1h-cache-write corrected API-equivalent costs matching \cref{tab:route2-main}). Com.: exact post-2024 GCC first-failing commits.}}
  \label{tab:v4-per-run}
  \scriptsize\setlength{\tabcolsep}{3.5pt}
  \begin{tabular}{@{}llrrrrrrr@{}}
    \toprule
    \textbf{Run} & \textbf{Pinned CPUs} & \textbf{Sub.} & \textbf{Pass} & \textbf{L3} & \textbf{Com.} & \textbf{Valid} & \textbf{Med.\ Ctx} & \textbf{Cost} \\
    \midrule
    \texttt{b05-FARM-6c} & \texttt{0--5} & 20 & 13 & 6 & 2 & 65.0\% & 37.2K & \$34.86 \\
    \texttt{b06-FARM-6c} & \texttt{18--23} & 27 & 22 & 13 & 5 & 81.5\% & 34.1K & \$36.23 \\
    \texttt{b07-FARM-6c} & \texttt{6--11} & 23 & 12 & 9 & 2 & 52.2\% & 38.0K & \$36.99 \\
    \texttt{b08-FARM-6c} & \texttt{12--17} & 30 & 21 & 14 & 5 & 70.0\% & 33.6K & \$28.01 \\
    \midrule
    \texttt{b05-FARM-Base} & \texttt{6--11} & 11 & 3 & 3 & 1 & 27.3\% & 36.1K & \$28.03 \\
    \texttt{b06-FARM-Base} & \texttt{6--11} & 29 & 28 & 17 & 1 & 96.5\% & 40.7K & \$37.79 \\
    \texttt{b07-FARM-Base} & \texttt{12--17} & 14 & 1 & 1 & 1 & 7.1\% & 34.7K & \$28.08 \\
    \texttt{b08-FARM-Base} & \texttt{6--11} & 25 & 18 & 11 & 5 & 72.0\% & 35.8K & \$33.92 \\
    \midrule
    \texttt{b05-FARM-2c} & \texttt{18--19} & 7 & 2 & 1 & 1 & 28.6\% & 35.2K & \$24.60 \\
    \texttt{b06-FARM-2c} & \texttt{0--1} & 9 & 3 & 3 & 1 & 33.3\% & 40.2K & \$25.98 \\
    \texttt{b07-FARM-2c} & \texttt{18--19} & 12 & 7 & 7 & 2 & 58.3\% & 34.1K & \$27.65 \\
    \texttt{b08-FARM-2c} & \texttt{0--1} & 19 & 12 & 10 & 3 & 63.2\% & 34.2K & \$32.43 \\
    \midrule
    \texttt{b05-Standalone} & \texttt{12--17} & 13 & 6 & 6 & 1 & 46.2\% & 232.6K & \$67.05 \\
    \texttt{b06-Standalone} & \texttt{12--17} & 6 & 4 & 4 & 2 & 66.7\% & 222.6K & \$56.52 \\
    \texttt{b07-Standalone} & \texttt{0--5} & 6 & 1 & 1 & 1 & 16.7\% & 259.9K & \$82.43 \\
    \texttt{b08-Standalone} & \texttt{18--23} & 9 & 3 & 3 & 1 & 33.3\% & 197.7K & \$46.02 \\
    \bottomrule
  \end{tabular}
\end{table}

\paragraph{Target-Dependent Interfaces Beyond GCC.}
Transferring \tool to LLVM/Clang, CompCert, smart-contract compilers (\texttt{solc}, \texttt{solx}, Vyper), and SMT solvers (Z3~\citep{demoura2008z3}, cvc5~\citep{barbosa2022cvc5}) changes only the valid-input filter and differential objective (\cref{tab:extension-full}).\footnote{Most smart-contract reports and the SMT-solver reports came from earlier agent teams without the daemon; four \texttt{solx} and three Vyper reports came from the full framework.}

\begin{table}[htb]
  \centering
  \caption{Valid inputs and differential objective for each target (checked December~21, 2026). Rep.: total reports; Fix.: fixed; Conf.: confirmed open; Pend.: pending; D/R: duplicate or not planned.}
  \label{tab:extension-full}
  \scriptsize\setlength{\tabcolsep}{2.4pt}
  \begin{tabular}{@{}>{\raggedright\arraybackslash}p{1.25cm}l>{\raggedright\arraybackslash}p{2.95cm}>{\raggedright\arraybackslash}p{2.95cm}rrrrr@{}}
    \toprule
    Domain & Target & Valid input & Objective & Rep. & Fix. & Conf. & Pend. & D/R \\
    \midrule
    C compilers & GCC & UBSan, ASan, auto-var-init & \texttt{-O0} vs.\ \texttt{-O3} output & 107 & 36 & 51 & 9 & 11 \\ \addlinespace[2pt]
    & LLVM & GCC+Clang sanitizers (incl.\ MSan) & \texttt{-O0} vs.\ \texttt{-O3} output & 71 & 15 & 29 & 26 & 1 \\ \addlinespace[2pt]
    & CompCert & UB-free C subset for CompCert & CompCert vs.\ unopt.\ C output & 3 & 2 & 0 & 0 & 1 \\
    \midrule
    Smart contracts & \texttt{solc} & No gas/block/balance dep.; mem-safe asm & Unopt.\ vs.\ opt.\ tx effects & 7 & 4 & 1 & 1 & 1$^{a}$ \\ \addlinespace[2pt]
    & \texttt{solx} & Same as \texttt{solc} & \texttt{solc} unopt.\ vs.\ \texttt{solx} opt.; hang $>20$s & 12 & 7 & 1 & 2 & 2 \\ \addlinespace[2pt]
    & Vyper & No env builtins or arg-order dep. & Unopt.\ vs.\ opt.; legacy vs.\ Venom & 7 & 1 & 6 & 0 & 0 \\
    \midrule
    SMT solvers & Z3 & QF logic, 1 \texttt{check-sat}, no div-by-0 & \texttt{sat} model check; cross-solver \texttt{unsat} & 9 & 1 & 0 & 0 & 8$^{b}$ \\ \addlinespace[2pt]
    & cvc5 & Same as Z3 & \texttt{sat} on unsat formula; model check fails & 2 & 2 & 0 & 0 & 0 \\
    \bottomrule
  \end{tabular}

  \smallskip
  \parbox{\linewidth}{\footnotesize $^{a}$Closed not planned (ABI encoder removed in next release). $^{b}$Closed under Z3's fuzzer-report policy requiring a patch; no maintainer disputed the bugs.}
\end{table}

\fi

\end{document}